\documentclass[11pt]{article}

\usepackage[utf8]{inputenc}
\usepackage[T1]{fontenc}
\usepackage[margin=1in]{geometry}

\usepackage{amsmath}
\usepackage{amssymb}
\usepackage{amsthm}
\usepackage{mathtools}
\usepackage{stmaryrd}
\usepackage{array}
\usepackage{multicol}
\usepackage{enumitem}
\usepackage{algorithm}
\usepackage[noend]{algpseudocode}
\usepackage{authblk}

\usepackage[maxnames=99,backend=bibtex]{biblatex}
\usepackage[hidelinks]{hyperref}
\usepackage{orcidlink}

\newcommand{\Input}{\State \textbf{Input: }}

\newcommand{\sfX}{{\sf X}}

\newcommand{\sfZ}{{\sf Z}}

\newcommand{\rs}{{\sf rs}}
\renewcommand{\dim}{{\sf dim}}
\renewcommand{\ker}{{\sf ker}}
\newcommand{\wt}{{\sf wt}}
\renewcommand{\sup}{{\sf supp}}
\newcommand{\rk}{{\sf rank}}

\newcommand*{\boldone}{\text{\usefont{U}{bbold}{m}{n}1}}
\newcommand*{\boldzero}{\text{\usefont{U}{bbold}{m}{n}0}}

\newcommand{\F}{{\mathbb F}}

\newcommand{\Z}{{\mathbb Z}}

\newcommand{\C}{{\mathbb C}}

\newcommand{\cC}{{\mathcal C}}

\newcommand{\cP}{{\mathcal P}}
\newcommand{\cQ}{{\mathcal Q}}

\newcommand{\cS}{{\mathcal S}}

\newcommand{\ba}{{\mathbf a}}
\newcommand{\bb}{{\mathbf b}}
\newcommand{\bc}{{\mathbf c}}
\newcommand{\bd}{{\mathbf d}}

\newcommand{\bu}{{\mathbf u}}
\newcommand{\bv}{{\mathbf v}}
\newcommand{\bw}{{\mathbf w}}
\newcommand{\bx}{{\mathbf x}}
\newcommand{\by}{{\mathbf y}}
\newcommand{\bz}{{\mathbf z}}

\renewcommand{\o}{\omega}

\AtBeginDocument{\renewcommand{\d}{\delta}}

\def\s{\sigma}

\newtheorem{theorem}{Theorem}
\newtheorem{lemma}[theorem]{Lemma}
\newtheorem{definition}[theorem]{Definition}
\newtheorem{example}[theorem]{Example}
\newtheorem{corollary}[theorem]{Corollary}

\allowdisplaybreaks
\theoremstyle{definition}
\newtheorem{remark}{Remark}

\title{Codes from $n$-adic Matrices: Structure and Operations\thanks{This work was supported in part by the Commonwealth Cyber Initiative.}}

\author[1]{Anthony G\'omez-Fonseca\,\orcidlink{0000-0002-3569-9304}}
\author[2]{Gretchen L. Matthews\,\orcidlink{0000-0002-8977-8171}}
\author[2]{Kirsten D. Morris\,\orcidlink{0009-0003-9554-2290}\thanks{Corresponding author.}}
\author[1]{Tefjol Pllaha\,\orcidlink{0000-0001-6280-2648}}

\affil[1]{Department of Mathematics \& Statistics, University of South Florida, Tampa, FL, USA\protect\\ \texttt{\{agomezfonseca, tpllaha\}@usf.edu}}
\affil[2]{Department of Mathematics, Virginia Tech, Blacksburg, VA, USA\protect\\ \texttt{\{gmatthews, kdmorris\}@vt.edu}}

\date{}

\begin{document}

\maketitle

\begin{abstract}
Many important families of error-correcting codes, including low-density parity-check (LDPC) codes and quantum CSS codes, can be described by binary matrices. Matrices with additional structure allow for compact code representation,  facilitate encoding and decoding algorithms, and aid in code analysis. In this paper, we advance the study of $n$-adic matrices and associated codes by establishing structural properties of $n$-adic and $n$-adic permutation matrices, including their block-circulant behavior under multiplication, rank characterization through
Fourier methods, orthogonality conditions, and criteria for invertibility, all relying on the behavior of signature rows. We derive bounds on the girth of the associated Tanner graphs, a parameter that plays a key role in the success of iterative decoding algorithms. We define new code constructions that avoid the commutativity required in prior work, giving rise to new linear and new quantum codes. In addition, we provide an algorithm using signature rows for matrix multiplication in this setting.
\end{abstract}


\section{Introduction}

Error-correcting codes ensure reliable and efficient data communication, storage, and transfer. Linear codes are designed as vector subspaces of $\F_2^n$ with special properties, where $\F_2=\{0,1\}$ denotes the binary field, and they protect data from noise by including redundancy. Matrices over finite fields play a crucial role in coding theory, supporting both encoding and decoding along with code storage. Indeed, for a linear code $\cC$, any string $\bx$ of data in $\F_2^k$ is encoded as a codeword $\bc:=\bx M$ where $M$ is a $k \times n$ matrix with entries in $\F_2$. Errors may be detected via a syndrome calculation that takes a received word $\by \in \F_2^n$ and calculates $\by H^\top$, where $H$ is a matrix whose kernel is $\cC$; $\cC$ then detects an error if $\by H^\top \neq {\bf 0}$. Properties of the matrices $M$ and $H$, along with the selected encoding and decoding algorithms, govern code performance. This is the case not only for the setting above where data consists of strings of binary symbols but also for many codes that protect quantum information. A large family of quantum codes, known as CSS codes due to their discovery by Calderbank and Shor \cite{CS96} and independently by Steane \cite{Steane96}, is formed from linear codes as well. A primary goal of coding theory is to balance the tradeoffs between efficiency, error-correcting capability, and other properties that govern their practicality, including code storage.

Since the beginning of coding theory, there has also been a tension between random and algebraic constructions. Shannon's Theorem, which ushered in the field, relies on a random coding argument to prove the existence of codes operating arbitrarily close to capacity with vanishing error probability. Because the proof of Shannon's Theorem was nonconstructive, researchers sought families of codes that behaved as those in Shannon's Theorem.
The earliest explicit codes,  including binary Hamming codes \cite{Hamming1950}, Golay codes \cite{Golay1949Binary, Golay1949}, BCH codes \cite{BoseRayChaudhuri1960, Hocquenghem1959}, and Reed-Solomon codes \cite{ReedSolomon1960}, are all cyclic. Recall that a code $\cC$ is cyclic provided for every codeword $\bc=(c_1, \dots, c_n) \in \cC$, its cyclic shift $(c_n, c_1, \dots, c_{n-1})\in \cC$ is also a codeword of $\cC$. This structure is useful. For instance, a cyclic code can be captured as an ideal of the ring \(\mathbb{F}_2[x]/(x^n-1)\). Moreover, to store a cyclic code, one only needs to store a representative for each of its cyclic shifts. More generally, one may consider a quasi-cyclic code to be one in which there exists a positive integer $r < n$ such that for every codeword $\bc=(c_1, \dots, c_n) \in \cC$, its cyclic shift by $r$ positions $(c_{n-r+1}, \dots, c_n, c_1, \dots, c_{n-r})\in \cC$. Quasi-cyclic codes can be described by block-circulant matrices, meaning those whose rows are cyclic shifts of one another,  which facilitates implementation. However, as we explain below, this same structure can prove to be a hindrance at times, motivating the more general $n$-adic matrices that are the focus of this paper.

In 1960, complementing the algebraic constructions of the day, Gallager introduced codes based on random sparse matrices and accompanying iterative decoding algorithms \cite{Gallager1960}. This seminal work, along with Tanner's 1981 introduction of a graphical representation of these matrices \cite{tan81}, was largely overlooked until the 1990s, when MacKay and Neal rediscovered what we now call low-density parity-check (LDPC) codes. LDPC codes play a key role in modern communications and are included in the 5G standard \cite{5G}.

Large LDPC codes can be constructed by using a small base graph, called a protograph, together with graph lifts \cite{tho03}. In \cite{foss}, it was shown that LDPC codes constructed from circulant permutation matrices have Tanner graphs with girth at most $12$. Girth is a key parameter for LDPC codes, as short cycles in the Tanner graph lead to feedback loops in iterative decoding algorithms, which can lead to poor performance. Cycles in the Tanner graph arise from overlaps in the supports of rows in the associated matrix. Dyadic and $n$-adic matrices allow for more flexibility in this distribution. In \cite[Remark 2 and Theorem 4.19]{gfmmp26a}, we proved that the girth of the Tanner graph corresponding to a dyadic matrix and a protograph of girth $g$ is at most $2g$, while for an $n$-adic matrix with certain protographs, a girth of $ng$ is possible.  Dyadic and, more generally, $n$-adic matrices provide an alternative lifting framework in which the shifts are indexed by elements of $\mathbb{Z}_n^\ell$. They retain the structured nature of cyclic and quasi-cyclic constructions while allowing the underlying additive group and the arrangement of the lifted blocks to vary and be more general. We showed that the girth of a Tanner graph obtained from an $n$-adic lift is bounded in terms of the girth of the protograph, with the resulting bound depending on both the lifting parameter and the additive structure of the shift group. These observations motivate a systematic study of the matrix operations underlying $n$-adic code constructions.

An $n$-adic matrix of size $N\times N$, where $N=n^\ell$, is completely determined by a signature row with $N$ coordinates. Thus, although the matrices occurring in a lifted parity-check matrix may be large, their defining data can be stored and manipulated through their signatures. The case $n=2$ gives dyadic matrices, while the case $\ell=1$ gives the ``reverse circulant matrices'', meaning circulant matrices up to permutation of columns. More generally, quasi-$n$-adic matrices are obtained by arranging $n$-adic matrices as blocks, thereby combining the compact representation of an algebraic lift with the flexibility of a protograph. This structure is also related to reproducible code families, in which a large parity-check matrix is specified by a small amount of data together with a prescribed family of transformations~\cite{mpk24}. Such compact descriptions are useful for implementation and analysis of structured LDPC codes, as well as  for code-based cryptography, where reducing the representation of large public matrices is an important consideration~\cite{banegas2020designing}. In this paper, we develop methods for multiplying $n$-adic matrices using their signature rows and associated permutation data. These methods give explicit descriptions of products of arbitrary finite sequences of $n$-adic matrices and allow the computations to be carried out without expanding the matrices to their full $N\times N$ form. The resulting savings are particularly relevant when $N$ is large and when the matrices occur as blocks in structured LDPC or CSS parity-check matrices.

The same algebraic structure is relevant to quantum error correction.  CSS codes ~\cite{CS96,Steane96} are constructed from pairs of classical codes, or equivalently from pairs of parity-check matrices, satisfying an orthogonality condition such as $H_\sfX H_\sfZ^{\mathsf T}=\boldzero$. Consequently, matrix families for which rank and orthogonality conditions can be studied explicitly provide useful tools for constructing and analyzing quantum LDPC codes~\cite{bbs25,bbbcs26}. Commutative matrix families, including circulant constructions, are convenient in this setting because products can be reordered when verifying orthogonality. On the other hand, requiring all constituent matrices to commute  restricts the available choices and may impose limitations on the dimensions or Tanner-graph structures of the resulting codes. A goal of this paper is therefore to determine which useful operations remain available for $n$-adic matrices when full commutativity is not present, and to apply these operations to the construction of classical and quantum codes. In particular, we analyze the block-circulant behavior of products of $n$-adic permutation matrices, characterize rank and orthogonality using signature and Fourier data, derive girth bounds for the associated Tanner graphs, and develop code constructions based on centralizers and controlled noncommutativity. We also give a signature-based multiplication algorithm, providing an efficient way to perform these operations while preserving the compact representation that motivates the $n$-adic framework.

\textbf{Contributions. } In this paper, we determine structural properties of $n$-adic matrices and associated classical and quantum codes.
We provide a recursive construction of $n$-adic permutation matrices in Theorem~\ref{thm_linear_structure_nadics}
and show that their products are block-circulant matrices in Theorem~\ref{thm_nadics_circulant_block}. We use Fourier methods to demonstrate that the rank of an $n$-adic matrix is the weight of an associated vector (see Theorem~\ref{T-invertible}), and in Theorem~\ref{thm9}, we characterize matrix orthogonality through the supports of the corresponding Fourier transforms; additional rank and invertibility results are established immediately thereafter, including a tensor-product rank formula.
For the associated codes, Theorems~\ref{thm_girth_upper_bound_single_nadics} and~\ref{thm_nxn_nadic_girth_upperbound_12} provide upper bounds on the girth of Tanner graphs arising from $n$-adic and quasi-$n$-adic parity-check matrices. The paper then develops code constructions based on centralizers and commuting $n$-adic permutation matrices: Theorems~\ref{thm_centralizer_nadic} and~\ref{thm_centralizer_n_even_odd} describe the relevant centralizers, while Theorem~\ref{thm_orthogonality_construction_B} establishes the orthogonality of the resulting parity-check matrices.
These orthogonality results also yield self-orthogonal and dual-containing
classical codes that can be used in CSS constructions, as illustrated by the
$n$-adic code constructions and parameter examples.
Finally, Theorem~\ref{thm_multiplication_nadics} gives a formula for multiplying an arbitrary number of $n$-adic matrices, leading to the signature-based multiplication procedure in Algorithm~\ref{algorithm_multiplication_two_nadic_matrices}; the inversion procedure is presented in Algorithm~\ref{algorithm_inverse_nadic_matrix}.  These results show that $n$-adic structure provides compact representations, explicit control of rank, orthogonality, girth, and invertibility, and a flexible framework for constructing structured classical and quantum error-correcting codes.

\textbf{Organization. } This paper is organized as follows. This section concludes with notation. Section \ref{sec:prelim} reviews necessary background and preliminary notions. Structural properties of $n$-adic matrices and results on rank and orthogonality are provided in Section \ref{sec:structural}. Section \ref{sec:girth_analysis_nadics} contains results on girth analysis of $n$-adic and quasi-$n$-adic codes, as well as codes constructed from a combination of both $n$-adic and block-circulant matrices. New code constructions are found in Section \ref{sec:generalization}. Section \ref{sec:multiplication_nadics} addresses the multiplication of $n$-adic matrices, focusing on an algorithm that depends only on the signature rows, and invertibility. Examples are provided throughout the paper. The paper concludes with a summary and open questions in Section \ref{sec:conclusion}.

\textbf{Notation. } All vectors will be row vectors and will be denoted with bold letters. Matrices will be denoted with italic capital letters. The all-zero and all-one vectors in $\F_2^n$ will be denoted ${\bf 0}_n$ and ${\bf 1}_n$, respectively.
The $n\times n$ zero matrix and the $n\times n$ all-one matrix will be denoted $\boldzero_n$ and $\boldone_n$, respectively. The subscript will be dropped when the context is clear.
The row space and the (right) kernel of a matrix $A$ will be denoted $\rs(A)$ and $\ker(A)$,  respectively.
The space of binary $m\times n$ matrices is denoted by $\F_2^{m\times n}$. Given $A \in \F_2^{m \times n}$, the entry of $A$ in row $i$ and column $j$ is denoted by $A_{i,j}$. The transpose of $A$ is denoted by $A^\top$.
We will use the notation $[n]=\{0,1,\ldots, n-1\}$.

A binary linear $[n,k]$ code $\cC$ is a $k$-dimensional subspace of $\F_2^n$. We will use the term code to mean binary linear code. The parameter $n$ is called the length of the code.
The support of a vector $\bx\in\F_2^n$ is $\sup(\bx):= \{i\in [n]\mid x_i \neq 0 \}$.
The Hamming weight of a vector $\bx$ is $\wt(\bx):=|\sup(\bx)|$, and the Hamming distance of  $\cC$ is $d(\cC) = {\sf min}\{\wt(\bx)\mid \bx\in\cC, \bx\neq {\bf 0}_n\}$.
If the code has Hamming distance $d$, then it is called an $[n,k,d]$ code.
For a code $\cC$, a matrix $M$ is called a generator matrix if $\rs(M) = \cC$ and a parity-check matrix if $\ker(M) = \cC$. Note here that we require neither generator matrices nor parity-check matrices to be full rank. The dual of  $\cC$ is defined as $\cC^\perp:=\{\bx\in \F_2^n \mid \bx\bc^\top = 0, \text{ for all }\bc\in \cC\}$.
We have that $\dim(\cC^\perp) = n-k$. By the definition, it follows that a generator matrix of a code is a parity-check matrix of its dual and vice-versa, that is, $\cC = \rs(G) = \ker(H)$ if and only if $\cC^\perp = \rs(H) = \ker(G)$.
A code $\cC$ is called self-orthogonal (resp., self-dual) if $\cC \subseteq \cC^\perp$ (resp., $\cC = \cC^\perp$). Note that for $[n,k]$ self-dual codes we necessarily have $k = n/2$ and self-dual codes of odd length cannot exist. Analogously, a code $\cC$ is called dual-containing if $\cC^\perp \subseteq \cC$.
Since $(\cC^\perp)^\perp = \cC$, we have that $\cC$ is self-orthogonal if and only if $\cC^\perp$ is dual-containing.
The focus of this paper is \textbf{low-density parity-check codes} (LDPC), that is, codes $\cC = \ker(H)$ where $H$ is a sparse matrix.

In this paper, we also use the notion of permutation polynomials. Let $R\in\{\mathbb{Z}_N,\mathbb{F}_q\}$, where $N$ is a positive integer, and $q=p^m$ for some prime $p$ and a positive integer $m$. A polynomial $f\in R[x]$ is a permutation polynomial of $R$ if the function $f:c\rightarrow f(c)$ from $R$ into itself induces a permutation. Associated with $f$, there is a binary permutation matrix that has a 1 in position $(c,f(c))$ and 0 elsewhere.

\section{Preliminaries} \label{sec:prelim}

Let $n,\ell\geq1$ be integers and $N=n^\ell$.
We will consider $N\times N$ matrices whose rows and columns will be indexed using the elements of $\Z_n^\ell$ using the bijection
\begin{equation}\label{e-bijection}
\bx = (x_0,x_1,x_2,\ldots,x_{\ell-1})\in \Z_n^\ell \;\leftrightarrow\; x = \sum_{i=0}^{\ell-1} x_i n^{i} \in [N].
\end{equation}

\begin{definition}\label{def-nadic}
Let $n,\ell\geq1$ be integers and set $N=n^\ell$.
A matrix $M\in \F_2^{N\times N}$ is called an {\em $n$-adic matrix} if $M_{\bx,\by} = M_{{\bf 0},\bx+\by}$ for all $\bx, \by \in \Z_n^\ell$.
The {\em signature} of an $n$-adic matrix $M$, denoted $\s(M)$, is the first row $M_{{\bf 0},\bullet}$ of $M$. For $\bv \in \F_2^N$, we will denote by $M_\bv$ the corresponding $n$-adic matrix with signature $\bv$, that is, $\s(M_\bv) = \bv$.
A {\em quasi-$n$-adic matrix} is a block matrix where its blocks are $n$-adic matrices.
\end{definition}

When $n=2$, the matrices in Definition \ref{def-nadic} are called dyadic and quasi-dyadic matrices. It is worth noting that,
in Definition~\ref{def-nadic}, we use addition in $\Z_n^\ell$ but subtraction can be used analogously. Indeed, for $\bv\in \F_2^N$, let us instead define $C_\bv\in \F_2^{N\times N}$ by $(C_\bv)_{\bx,\by} = \bv_{\bx-\by}$, so that the first column of $C_\bv$ is $\bv^\top$. Then $M_\bv = C_\bv P$ where $P_{\bx,\by} = \d_{\bx,-\by}$.
This is because
\begin{equation}\label{e-circulant}
(C_\bv P)_{\bx,\by} = \sum_{\bz\in\Z_n^\ell}(C_\bv)_{\bx,\bz}P_{\bz,\by} = (C_\bv)_{\bx,-\by} = \bv_{\bx+\by} = (M_\bv)_{\bx,\by}.
\end{equation}
Similarly, one verifies that $PC_\bv P = C_\bv^\top$ and that
\begin{equation} \label{e:MvMv}
M_{\bv_1}M_{\bv_2} = C_{\bv_1}C_{\bv_2}^\top.
\end{equation}

It was shown in \cite[Theorem 3.2]{mpk24} that
a matrix $M\in \F_2^{n^\ell\times n^\ell}$ is $n$-adic with $\ell\geq 2$ if and only if $M$ is an $n\times n$ block matrix of the form $[B_{x+y}]_{x,y\in\Z_n}$, that is, the block in position $(x,y)$ depends only on $x+y\in\Z_n$, where each $B_c$ is an $n$-adic matrix in $\F_2^{n^{\ell-1}\times n^{\ell-1}}$.

\subsection{LDPC Codes}
Let $\mathcal{C}$ be a quasi-$n$-adic LDPC code, either $(d_v,d_c)$-regular or irregular, with block length $n^\ell\cdot n_v$ based on the $n_c\times n_v$ \textbf{protograph} \cite{tho03} described by the matrix $B={(b_{ij})}_{n_c\times n_v}$, where $b_{ij}$ is a nonnegative integer for $i\in[n_c]$ and $j\in[n_v]$.
Then $\mathcal{C}$ can be described by a (scalar) parity-check matrix $H={(H_{ij})}_{n_c\times n_v}$, where each $H_{ij}$, for $i\in[n_c]$ and $j\in[n_v]$, is a summation of $b_{ij}$ (non-overlapping) $n^\ell\times n^\ell$ $n$-adic permutation matrices if $b_{ij}$ is nonzero, and the $n^\ell\times n^\ell$ all-zero matrix if $b_{ij}=0$. Graphically, this operation is equivalent to taking an $n^\ell$-fold graph cover, or \textbf{lifting}, of the protograph. Here, $N=n^\ell$ is called the lifting factor.

From the parity-check matrix $H$, we construct a bipartite graph $G=(V,E)$, called a \textbf{Tanner graph} \cite{tan81}, by considering $H$ as its biadjacency matrix.
This bipartite graph represents the quasi-$n$-adic LDPC code $\mathcal{C}$ obtained from $H$. The set $V$ is the set of vertices (or nodes) and $E$ is the set of edges. Label the vertices of $G$ by $v_a$, for $a=0,1,2,\dots,|V|-1$, and the edges by $e_b$, for $b=0,1,2,\dots,|E|-1$. Each edge $e_b$ has the form $e_b=(v_a,v_c)$, for some $v_a,v_c\in V$, and the vertices $v_a$ and $v_c$ are called the \textbf{endpoints} of $e_b$. A
\textbf{walk} $W$ of length $m$ in the graph $G$ is an alternating sequence $W=v_0e_1v_1e_2\cdots v_{m-1}e_mv_m$ of vertices and edges such that $e_l=(v_{l-1},v_l)\in E$ for all $1\leq l\leq m$. The first vertex appearing in the alternating sequence, $v_0$, is called the \textbf{base point} of $W$. A walk $W$ is said to be \textbf{closed} if its two endpoints are the same, that is, when $v_0=v_m$. A closed walk $W$ is \textbf{backtrackless} if $e_l\neq e_{l+1}$ for all $l=1,2,\dots,m-1$. A backtrackless closed walk $W$ is \textbf{tailless} if $e_m\neq e_1$, and $W$ is called, in this case, a TBC walk. A \textbf{cycle} is a closed walk $W$ having distinct vertices and distinct edges, and if its alternating sequence has $k$ edges in it, then we call $W$ a $k$-cycle. The length of a shortest cycle is called the \textbf{girth} of the graph.

\subsection{CSS Codes}
For a positive integer $n$, the Pauli group on $n$ qubits $\cP_n$ is generated by $n$-fold Kronecker products of the Pauli matrices
\begin{equation}\label{e-pauli}
    {\sf I}_2,\quad \sfX = \begin{bmatrix}0&1\\1&0\end{bmatrix} ,\quad \sfZ = \begin{bmatrix}1&0\\0&-1\end{bmatrix},\quad {\sf Y} = i\sfX\sfZ.
\end{equation}
Then, a stabilizer group $\cS$ is a subgroup of $\cP_n$ that contains only commuting matrices but not $-{\sf I}_{2^n}$.
If we write a stabilizer $\cS$ in terms of its generators $\{s_1,\ldots,s_k\}$, then the corresponding quantum stabilizer code is the $2^{n-k}$-dimensional subspace of $\C^{2^n}$ consisting of all the states $|\psi\rangle$ that are stabilized by all of the generators $s_i$, that is $s_i|\psi\rangle = |\psi\rangle$.

It is convenient to think of the Pauli matrices in terms of the binary representation ${\sf I}_2 \leftrightarrow (0,0)$, ${\sf X} \leftrightarrow (1,0)$, ${\sf Z} \leftrightarrow (0,1)$, and ${\sf Y} \leftrightarrow (1,1)$.
Then, any $n$-qubit Pauli matrix $P\in \cP_n$ can be represented as $p = (p_\sfX\mid p_\sfZ) \in \F_2^{2n}$ where $p_\sfX,p_\sfZ \in \F_2^n$ have ones at those positions where $P$ has $\sfX$ and $\sfZ$ respectively.
With this representation, a stabilizer group yields a full rank $k\times 2n$ matrix $H = (H_{\sf X}\mid H_{\sf Z})$.
Two stabilizers commute if and only if their respective representations $h = (h_{\sf X}\mid h_{\sf Z}), g = (g_{\sf X}\mid g_{\sf Z})$ of $H$ are orthogonal with respect to the symplectic inner product $h\odot g := h_{\sf X}g_{\sf Z}^\top + h_{\sf Z}g_{\sf X}^\top$.
Cumulatively, this leads to
\begin{equation}\label{e-sip}
H\odot H:=H_{\sf X}H_{\sf Z}^\top + H_{\sf Z}H_{\sf X}^\top = \boldzero.
\end{equation}

An important class of stabilizer codes are the Calderbank-Shor-Steane (CSS) codes~\cite{CS96,Steane96}, defined by a pair of classical linear codes $\cC_{\sf X}, \cC_{\sf Z}\subset \F_2^n$ such that $\cC_{\sf X}^\perp\subset \cC_{\sf Z}$.
This condition forces two respective parity-check matrices $H_{\sf X}$ and $H_{\sf Z}$ to satisfy $H_{\sf Z}H_{\sf X}^\top = \boldzero$ and thus the matrix
\begin{equation}
H = \left[\!\!\begin{array}{c|c}H_{\sf X}&0\\0&H_{\sf Z} \end{array}\!\!\right]
\end{equation}
satisfies~\eqref{e-sip} and defines a stabilizer code.
If $\cC_\sfX,\,\cC_\sfZ$ have parameters $[n, k_\sfX,d_\sfX]$, $[n,k_\sfZ,d_\sfZ]$ respectively, then the corresponding quantum code, which will be denoted $\cQ(\cC_\sfX,\cC_\sfZ)$, has parameters $[\![n,k_\sfZ+k_\sfX-n,\geq\min\{d_\sfZ,d_\sfX\}]\!]$.

A quantum LDPC (QLDPC) code then is a quantum code with low-weight stabilizers or, equivalently, a sparse parity-check matrix $H$.

\section{Structural Properties of $n$-adic Matrices} \label{sec:structural}
In this section, we give the definition of $n$-adic matrices~\cite{mpk24} along with some basic structural properties that will be leveraged throughout the paper.

\subsection{$n$-adic Permutation Matrices}
\label{subsec:nadic_structure}

In this subsection, we focus on $n$-adic permutations which are $n$-adic matrices with signature of weight 1.
As we will see, $n$-adic permutations play a central role and serve as building blocks of $n$-adic matrices.

\begin{theorem}
\label{thm_linear_structure_nadics}
Let $M=M_{\mathbf{a}}$ be the $n$-adic permutation matrix of size $N\times N$ with a one in the $a$th position of its signature row.
Let $B_0=\left[\begin{matrix}1\end{matrix}\right]$ be the $1\times1$ protograph with unique entry equal to 1.
For $1\leq i\leq\ell$, let $B_i$ be the matrix obtained by replacing all the entries equal to 1 in $B_{i-1}$ with the permutation matrix determined by the linear permutation polynomial $(n-1)x+a_{\ell-i}\in\mathbb{Z}_n[x]$, and the entries equal to 0 with the $n\times n$ all-zero matrix.
Then $M$ is the $\ell$-lift obtained from $B_0$ and the sequence of polynomials ${\left((n-1)x+a_{\ell-i}\right)}_{1\leq i\leq\ell}$, that is, $M=B_{\ell}$.
\end{theorem}
\begin{proof}
To illustrate where the linear permutation polynomials come from, first, let us take $\ell=1$, so $\mathbf{a}=(a_0)=(a)\in\mathbb{Z}_n$.
Since $M$ is an $n$-adic matrix, it follows from the definition that $M_{\mathbf{x},\mathbf{y}}=M_{\mathbf{0},\mathbf{x}+\mathbf{y}}=M_{0,x+y\mod n}=M_{0,a}$.
From this, $x+y=a\mod n$, which implies that $y=-x+a=(n-1)x+a\mod n$.
The result follows since we take $x\in\mathbb{Z}_n$.

Now, let $\ell>1$, so $\mathbf{a}=(a_0,a_1,a_2,\dots,a_{\ell-1})\in\mathbb{Z}_n^\ell$.
By Theorem 3.2 in \cite{mpk24}, $M$ is an $n\times n$ $n$-adic array of $n^{\ell-1}\times n^{\ell-1}$ $n$-adic matrices $M_{\mathbf{x},\mathbf{y}}^{(1)}$.
Since $M$ is a permutation matrix, only one of those $n$-adic matrices $M_{\mathbf{x},\mathbf{y}}^{(1)}$ is nonzero in each block-row.
Moreover, that nonzero block is $M_{0,a_{\ell-1}}^{(1)}$ by the $n$-ary representation of $a$, so the permutation polynomial determining the nonzero blocks in the $n$-adic array of $n^{\ell-1}\times n^{\ell-1}$ $n$-adic matrices is $(n-1)x+a_{\ell-1}$. Hence, this polynomial determines $B_1$ as a lift of $B_0$.

Since $M_{0,a_{\ell-1}}^{(1)}$ is an $n^{\ell-1}\times n^{\ell-1}$ $n$-adic matrix, we can see it as an $n\times n$ $n$-adic array of $n^{\ell-2}\times n^{\ell-2}$ $n$-adic matrices $M_{\mathbf{x},\mathbf{y}}^{(2)}$.
As before, since $M_{0,a_{\ell-1}}^{(1)}$ is a permutation matrix, only one of those $n$-adic matrices $M_{\mathbf{x},\mathbf{y}}^{(2)}$ is nonzero in each block-row and that nonzero block is $M_{0,a_{\ell-2}}^{(2)}$.
The permutation polynomial that determines the nonzero blocks in the $n$-adic array of $n^{\ell-2}\times n^{\ell-2}$ $n$-adic matrices is $(n-1)x+a_{\ell-2}$ and this polynomial determines $B_2$ as a lift of $B_1$.
If we continue in this fashion, the second to last iteration of the process gives the permutation matrix $M_{0,a_{1}}^{(\ell-1)}$, which is an $n\times n$ array of $n\times n$ $n$-adic matrices $M_{\mathbf{x},\mathbf{y}}^{(\ell)}$.
The nonzero blocks in this $n\times n$ array are determined by the permutation polynomial $(n-1)x+a_{1}$, and this polynomial determines $B_{\ell-1}$ as a lift of $B_{\ell-2}$.
Finally, the nonzero matrix in the first block-row corresponding to the matrices $M_{\mathbf{x},\mathbf{y}}^{(\ell)}$ is $M_{0,a_0}^{(\ell)}$, and it is the permutation matrix determined by the permutation polynomial $(n-1)x+a_{0}$.
Therefore, we obtain $B_{\ell}$ by lifting $B_{\ell-1}$ using this last permutation polynomial, and hence $B_{\ell}$ is equal to $M$. This concludes the proof.
\end{proof}

In the following example, we exemplify Theorem~\ref{thm_linear_structure_nadics}.
\begin{example}
\label{example_nadics_as_l_lift}
Let $n=2$, $\ell=3$, and $a=5\in[N]$. We follow the lifting process of Theorem~\ref{thm_linear_structure_nadics} to construct the $N\times N$ dyadic matrix $M$ with a one in the 5th position of its signature row (recalling that indexing starts at 0, so this means the 6th coordinate).
Notice that $\mathbf{a}=(a_0,a_1,a_2)=(1,0,1)\in\mathbb{Z}_2^3$, so the corresponding permutation polynomials are $f_{a_0}=x+1$, $f_{a_1}=x$, and $f_{a_2}=x+1$.
The permutation polynomial $f_{a_1}$ corresponds to the $2\times2$ identity matrix, and both $f_{a_0}$ and $f_{a_2}$ correspond to the $2\times2$ anti-diagonal identity matrix.
Then the lifting process follows
\begin{equation*}
\underbrace{\left[\begin{matrix}1\end{matrix}\right]}_{B_0} \stackrel{f_{a_2}}{\longrightarrow} \underbrace{\left[\begin{matrix} 0&1 \\ 1&0 \end{matrix}\right]}_{B_1} \stackrel{f_{a_1}}{\longrightarrow} \underbrace{\left[\begin{array}{cc|cc} 0&0&1&0 \\ 0&0&0&1 \\\hline 1&0&0&0 \\ 0&1&0&0 \end{array}\right]}_{B_2} \stackrel{f_{a_0}}{\longrightarrow} \underbrace{\left[\begin{array}{cc|cc|cc|cc} 0&0&0&0&0&1&0&0 \\
0&0&0&0&1&0&0&0 \\ \hline
0&0&0&0&0&0&0&1 \\
0&0&0&0&0&0&1&0 \\ \hline
0&1&0&0&0&0&0&0 \\
1&0&0&0&0&0&0&0 \\ \hline
0&0&0&1&0&0&0&0 \\
0&0&1&0&0&0&0&0 \end{array}\right]}_{B_3}.
\end{equation*}
Hence, $M=B_3$ is the $N\times N$ dyadic matrix with a one in the 5th position of its signature row.
\end{example}

\begin{remark}
\label{remark_nadics_kronecker}
The proof of Theorem~\ref{thm_linear_structure_nadics} and Example~\ref{example_nadics_as_l_lift} suggest that an $n^\ell\times n^\ell$ $n$-adic permutation matrix can be described as a Kronecker product of $\ell$ $n$-adic permutation matrices of size $n\times n$. For this, if $\mathbf{a}=(a_0,a_1,a_2,\dots,a_{\ell-1})\in\mathbb{Z}_n^\ell$, then $M_{\mathbf{a}}=M_{\mathbf{a}_{\ell-1}}\otimes M_{\mathbf{a}_{\ell-2}}\otimes\cdots\otimes M_{\mathbf{a}_{0}}$, where $\otimes$ denotes the Kronecker product and $M_{\mathbf{a}_k}$ denotes the $n$-adic permutation matrix of size $n\times n$ with a one in the $a_k$th position of its signature row.
\end{remark}

In Theorem 3.5 in \cite{mpk24}, it is shown that the set of $N\times N$ $n$-adic matrices over a field $\mathbb{F}$ is neither closed under multiplication nor commutative. In the following theorem, we show that the product of two $n$-adic permutation matrices, although not staying within the set of $n$-adic matrices, gives a block-circulant permutation matrix.
\begin{theorem}
\label{thm_nadics_circulant_block}
Let $A$ and $B$ be two $n$-adic permutation matrices of size $N\times N$.
Then $AB$ is a block-circulant permutation matrix where each nonzero block is again a block-circulant permutation matrix.
In particular, if $\ell=1$, then $AB$ is a circulant permutation matrix.
\end{theorem}
\begin{proof}
To illustrate where the block-circulant structure comes from, first, let us take $\ell=1$ and suppose that $f_a(x)=(n-1)x+a$ and $f_b(x)=(n-1)x+b$ are the linear permutation polynomials corresponding to the $n$-adic permutation matrices $A$ and $B$, respectively, as in Theorem~\ref{thm_linear_structure_nadics}.
The product $AB$ corresponds to the composition
\begin{equation*}
f_b(f_a(x)) = (n-1)[(n-1)x+a]+b = {(n-1)}^2x+(n-1)a+b = x+(b-a) \in\mathbb{Z}_n[x],
\end{equation*}
which is a monic linear permutation polynomial and corresponds to a circulant permutation matrix.

Now suppose that $\ell>1$ and let $A$ and $B$ be the $n$-adic permutation matrices of size $N\times N$ with a one in the $a$th and $b$th positions of their signature rows, respectively.
Let $\mathbf{a}=(a_0,a_1,a_2,\dots,a_{\ell-1})$ and $\mathbf{b}=(b_0,b_1,b_2,\dots,b_{\ell-1})$.
By Theorem 3.2 in \cite{mpk24}, both $A$ and $B$ are $n\times n$ $n$-adic arrays of $n^{\ell-1}\times n^{\ell-1}$ $n$-adic matrices.
For $x,y\in[n]$, let $A_{\mathbf{x},\mathbf{y}}^{(1)}$ and $B_{\mathbf{x},\mathbf{y}}^{(1)}$ denote the blocks in the position $(x,y)$ of $A$ and $B$, respectively.
Then $A_{\mathbf{x},\mathbf{y}}^{(1)}=A_{0,x+y\mod n}^{(1)}$ and $B_{\mathbf{x},\mathbf{y}}^{(1)}=B_{0,x+y\mod n}^{(1)}$. Since $A$ and $B$ are permutation matrices, the nonzero blocks in their corresponding first block-row are $A_{0,a_{\ell-1}}^{(1)}$ and $B_{0,b_{\ell-1}}^{(1)}$, respectively.
The permutation polynomials describing the positions of the nonzero blocks are given by $f_{a_{\ell-1}}(x)=(n-1)x+a_{\ell-1}$ and $f_{b_{\ell-1}}(x)=(n-1)x+b_{\ell-1}$, respectively.
The product $A_{0,a_{\ell-1}}^{(1)}B_{0,b_{\ell-1}}^{(1)}$ corresponds to the composition $f_{b_{\ell-1}}(f_{a_{\ell-1}}(x)) = x+(b_{\ell-1}-a_{\ell-1})$.
The same argument can be applied to every level in the lifting process described in Theorem~\ref{thm_linear_structure_nadics} to conclude that for $1\leq i\leq\ell-1$, the product $A_{0,a_{\ell-i}}^{(i)}B_{0,b_{\ell-i}}^{(i)}$ corresponds to the composition $f_{b_{\ell-i}}(f_{a_{\ell-i}}(x)) = x+(b_{\ell-i}-a_{\ell-i})$.
This means that $AB$ is a block-circulant permutation matrix where each nonzero block is again a block-circulant permutation matrix, and we conclude the proof.
\end{proof}

Let $A$ and $B$ be the $n$-adic permutation matrices of size $N\times N$ with a one in the $a$th and $b$th positions of their signature rows, respectively.
By Theorem~\ref{thm_nadics_circulant_block}, the block-circulant permutation matrix has sequence of linear permutation polynomials ${\left(x+(b_{\ell-i}-a_{\ell-i})\right)}_{1\leq i\leq\ell}$.
Let $\mathbf{x}=\mathbf{b}-\mathbf{a}$. We denote the product $AB$ by $C_{\mathbf{x}}^{\text{circ}}$.

Let us explore the fixed points of $n$-adic permutation matrices.
This will be useful in Section~\ref{subsec:combining_nadics_ncircs} to detect cycles in the Tanner graph of codes constructed using both $n$-adic and block-circulant permutation matrices.
First, consider the following lemma.

\begin{lemma}
\label{lemma_solutions_ax_equal_b_mod_n}
The equation $ax=b\mod n$ has a solution if and only if $d=\gcd(a,n)$ divides $b$. If this is the case, then the equation has $d$ solutions in $\mathbb{Z}_n$.
\end{lemma}
Let $s_{a,b,n}$ denote the number of solutions of the equation $ax=b\mod n$ in Lemma \ref{lemma_solutions_ax_equal_b_mod_n}.
\begin{theorem}
\label{thm_nadic_fixed_points_general}
The $n$-adic permutation matrix $M_{\mathbf{a}}$ of size $n^\ell\times n^\ell$ with a one in the $a$th position of its signature row has $\prod_{k=0}^{\ell-1} s_{n-2,-a_{\ell-1-k},n}$ fixed points.
\end{theorem}
\begin{proof}
First, let $\ell=1$. By Theorem~\ref{thm_linear_structure_nadics}, the linear permutation polynomial corresponding to $M_{\mathbf{a}}$ is $(n-1)x+a\in\mathbb{Z}_n[x]$.
The number of fixed points of $M_{\mathbf{a}}$ is determined by the solutions to the equation $(n-1)x+a=x\mod n$, or equivalently $(n-2)x=-a\mod n$, and it is equal to $s_{n-2,-a,n}$ by Lemma \ref{lemma_solutions_ax_equal_b_mod_n}.

Now let $\ell>1$. By Theorem~\ref{thm_linear_structure_nadics}, $M_{\mathbf{a}}$ can be seen as the $\ell$-lift determined by the sequence of linear permutation polynomials ${\left((n-1)x+a_{\ell-i}\right)}_{1\leq i\leq\ell}$ with $\mathbf{a}=(a_0,a_1,a_2,\dots,a_{\ell-1})$.
The $n\times n$ $n$-adic permutation matrix $B_1$,
obtained from the linear permutation polynomial $(n-1)x+a_{\ell-1}$, has $s_{n-2,-a_{\ell-1},n}$ fixed points.
To obtain $B_2$, the entries in $B_1$ that are equal to 0 are replaced with the $n\times n$ all-zero matrix, and the entries equal to 1 are replaced with the $n\times n$ $n$-adic permutation matrix determined by the linear permutation polynomial $(n-1)x+a_{\ell-2}$, which has $s_{n-2,-a_{\ell-2},n}$ fixed points.
This implies that $B_2$ has $s_{n-2,-a_{\ell-1},n}\cdot s_{n-2,-a_{\ell-2},n}$ fixed points. The result follows by repeating this process until the last iteration $B_\ell$.
\end{proof}

\begin{corollary}
\label{cor_nadic_no_fixed_points}
The $n$-adic permutation matrix $M_{\mathbf{a}}$ of size $n^\ell\times n^\ell$ with a one in the $a$th position of its signature row has no fixed points if and only if $\gcd(n-2,n)$ does not divide $-a_i$ for some $0\leq i\leq\ell-1$.
\end{corollary}
\begin{proof}
This is clear from Theorem~\ref{thm_nadic_fixed_points_general}.
\end{proof}

\begin{remark}
\label{remark_fixed_points_explicit}
Since $(n-1)x+a_k=x$ if and only if $2x=a_k$ in $\Z_n$, Theorem~\ref{thm_nadic_fixed_points_general} can be made explicit in this setting. If $n$ is odd, then $M_{\mathbf{a}}$ has exactly one fixed point. If $n$ is even, then $M_{\mathbf{a}}$ has $2^\ell$ fixed points if every digit $a_k$ is even, and no fixed points otherwise.
\end{remark}

\subsection{Rank and Orthogonality}
\label{subsec:nadics_rank_orthogonality}
In this subsection, we will rely on Fourier analysis on $\Z_n^\ell$ and recall some basic definitions. The reader is referred to~\cite{Terras_1999} for further details.

Let $M_\bv$ be an $n$-adic matrix with signature $\bv$. Here we fix $n$ to be odd so that there exists an $n$th primitive root of unity $\o$ over some field extension $\F_{2^e}$.
The {\bf Fourier transform} of $\bv\in \F_2^N$, denoted $\widehat{\bv}\in \F_{2^e}^N$, is defined via
\begin{equation*}
\widehat{\bv}_\bx = \sum_{\by\in \Z_n^\ell}\bv_\by\o^{\bx\by^\top}, \quad \bx\in \Z_n^\ell.
\end{equation*}
The Fourier transform satisfies
\begin{equation*}
\bv_\by = \sum_{\bx\in \Z_n^\ell}\widehat{\bv}_\bx\o^{-\bx\by^\top}.
\end{equation*}
Note here that the usual normalization factor $1/N$ equals 1 since $N=n^{\ell}$ is odd and the arithmetic uses characteristic 2.
The {\bf convolution} of two vectors $\bv,\bw\in \F_2^N$, denoted $\bv * \bw$, is defined via
\begin{equation*}
(\bv*\bw)_\bx = \sum_{\by \in \Z_n^\ell}\bv_{\by}\bw_{\bx-\by}.
\end{equation*}
Let us denote $\bv^\vee$ the vector that satisfies $(\bv^\vee)_\bx = \bv_{-\bx}$. With this notation and by the definition of $n$-adic matrices we have that
\begin{equation}\label{e-reversed}
(\bu M_\bv)_\bx = \sum_{\by\in \Z_n^\ell}\bu_\by M_{\by,\bx} = \sum_{\by\in \Z_n^\ell}\bu_\by\bv_{\bx+\by} = (\bu^\vee * \bv)_\bx.
\end{equation}

\begin{remark}\label{R-convolution}
We have the following immediate properties.
\begin{enumerate}[label=(\arabic*)]
\item $(\widehat{\bv*\bw})_\bx = \widehat{\bv}_\bx\cdot\widehat{\bw}_\bx$.
\item $(\widehat{\bv^\vee})_\bx = \widehat{\bv}_{-\bx}$.
\item $M_\bu M_\bv = C_{\bu*\bv^\vee}$.
\item Combining the first two properties with~\eqref{e-reversed}, we have $(\widehat{\bu M_\bv})_\bx = \widehat{\bu}_{-\bx}\widehat{\bv}_\bx$.
\end{enumerate}
\end{remark}

Since $\widehat{\bv}$ is a vector, we can still talk about its Hamming weight as $\wt(\widehat{\bv}) = |\sup(\widehat{\bv})| = |\{\bx\in \Z_n^\ell\mid \widehat{\bv}_\bx\neq 0\}|$.
The following result demonstrates that it determines the rank of the $n$-adic matrix $M_\bv$.

\begin{theorem}\label{T-invertible}
Let $n$ be odd. Then $\rk(M_\bv) = \wt(\widehat{\bv})$.
\end{theorem}
\begin{proof}
By~\eqref{e-circulant}, we have that $M_\bv = C_\bv P$ and since $P$ is a permutation matrix, we have that $\rk(M_\bv) = \rk(C_\bv)$.
Let $F = [\o^{\bx\by^\top}]_{\bx,\by}$ be the Fourier matrix, which itself is invertible.
Straightforward matrix multiplication implies that $FC_\bv F^{-1} = \Lambda$ where $\Lambda$ is the diagonal matrix of eigenvalues with diagonal entries $\Lambda_{\bx,\bx} = \widehat{\bv}_\bx$.
We then have $\rk(M_\bv) = \rk(\Lambda) = \wt(\widehat{\bv})$ and this rank, computed over $\F_{2^e}$, equals the rank over $\F_2$, since rank is invariant under field extension.
\end{proof}

For $\bv\in \F_2^{n^\ell}$, we have that $M_\bv$ is invertible if and only if $\wt(\widehat{\bv}) = n^\ell$. In this case, consider the vector $\bw$ with entries $\bw_\bx = \sum_{\by\in \Z_n^\ell}\o^{-\bx\by^\top}/\widehat{\bv}_\by$, for which we have $C_\bv^{-1} = F^{-1}\Lambda^{-1}F = C_\bw$.
Thus $M_\bv^{-1} = P^{-1}C_\bv^{-1} = P C_\bw$ (since $P = P^\top = P^{-1}$).
In addition, we have that
\begin{equation*}
(M_\bv^{-1})_{\bx,\by} = \sum_{\bz\in \Z_n^\ell} P_{\bx,\bz}(C_\bw)_{\bz,\by} = \sum_{\bz\in \Z_n^\ell} \delta_{\bx,-\bz}\bw_{\bz-\by} = \bw_{-\bx-\by},
\end{equation*}
which in turn implies that $M_\bv^{-1} = M_{\bw^\vee}$.

\begin{remark}
\begin{enumerate}[label=(\arabic*)]
\item By the definition of the Fourier transform, we have that $\widehat{\bv}_{\bf 0} = \sum_{\bx\in \Z_n^\ell}\bv_\bx = \wt(\bv)\pmod{2}$.
Thus, if $M_\bv$ is invertible, Theorem~\ref{T-invertible} implies in particular that $\widehat{\bv}_{\bf 0}\neq 0$ and thus $\wt(\bv)$ is odd necessarily.
\item Suppose $n=p$ is an odd prime such that 2 is a primitive root mod $p$.
For this case, if $\wt(\bv)$ is odd and if $\wt(\bv)<p$ then $M_\bv$ is invertible.
Indeed, partition $\Z^\ell_p$ into $p$ disjoint sets $H_{\bx, t} = \{\by\in \Z_p^\ell\mid \bx\by^\top = t\}$.
We have
\begin{equation}
\widehat{\bv}_\bx = \sum_{\by\in \Z_p^\ell}\bv_\by\o^{\bx\by^\top} = \sum_{t\in \Z_p}\left(\sum_{\by\in H_{\bx,t}}\bv_\by\right)\o^t
\end{equation}
Let $c_t = \sum_{\by\in H_{\bx,t}}\bv_\by$. The equation $\widehat{\bv}_{\bx} = 0$ can only occur in one of two ways: either if all $c_t$'s are zero or if all $c_t$'s are one (since the only non trivial equation is $1+\o+\cdots +\o^{p-1}=0$).
The former case cannot occur if $\wt(\bv)$ is odd whereas the latter case cannot occur if $\wt(\bv)<p$.
\item The case $n=2^e$ falls outside of the Fourier approach but nevertheless if $\wt(\bv)$ is odd then $M_\bv$ is invertible. Indeed, the subcase $e=1$ reduces to dyadic matrices in which case the statement is true~\cite[Corollary 3.6(3)]{mpk24}. Here we prove the stronger statement $M_\bv^n = \varepsilon I$ where $\varepsilon = \wt(\bv) \pmod2$.
For this, let $T_\ba$ be the matrix with entries $[T_\ba]_{\bx,\by} = \d_{\bx, \by+\ba}$. That is, $T_\ba$ shifts by $\ba$ elements of $\Z_n^\ell$, and as such, we have that $T_\ba^n = I$.
Additionally, we have that $C_\bv = \sum_{\bx\in \Z_n^\ell}\bv_\bx T_\bx$, and thus
\begin{equation}
C_\bv^n = \sum_{\bx\in \Z_n^\ell}\bv_\bx^n T_\bx^n = \left(\sum_{\bx\in \Z_n^\ell}\bv_\bx\right)I = \varepsilon I.
\end{equation}
From Equation (\ref{e:MvMv}), we have that $M_\bv^2 = C_\bv C_\bv^\top$.
Note that $C_\bv^{n/2}$ is symmetric because it is determined by the symmetric translation $T_\bx^{n/2} = T_{n\bx/2} = T_{-n\bx/2}$.
Finally, since $C_\bv$ commutes with $C_\bv^\top$, we have that, $M_\bv^n = (C_\bv C_\bv^\top)^{n/2} = (C_\bv)^{n/2}(C_\bv^\top)^{n/2} = C_\bv^n=\varepsilon I$.
\item If $\wt(\bv) = 1$, so that $M_\bv$ is an $n$-adic permutation, one straightforwardly verifies directly by the definition that $M_\bv^2 = I$; see also Section~\ref{subsec:nadic_structure} for more structural properties of $n$-adic permutations.
\end{enumerate}
\end{remark}

We end this section with a discussion of orthogonality of two $n$-adic matrices.
That is, determine when $M_{\bv}M_{\bw} = 0$.
For $S\subseteq \Z_n^\ell$, we will denote $-S = \{-\bx\mid\bx\in S\}$ so that $-\sup(\bv) = \sup(\bv^\vee)$.
We have the following.
\begin{theorem} \label{thm9}
Let $n$ be odd. Then $M_\bv M_\bw = 0$ if and only if $\sup(\widehat{\bv}) \cap -\sup(\widehat{\bw}) = \emptyset$.
\end{theorem}
\begin{proof}
Directly by the definition, we have that $M_\bv M_\bw = 0$ if and only if for all $\bx,\by\in \Z_n^\ell$
\begin{equation}
(M_\bv M_\bw)_{\bx,\by} = \sum_{\bz\in \Z_n^\ell}[M_{\bv}]_{\bx,\bz}[M_{\bw}]_{\bz,\by} = \sum_{\bz\in \Z_n^\ell}\bv_{\bx+\bz}\bw_{\bz+\by} = \sum_{\ba\in \Z_n^\ell}\bv_\ba\bw_{\ba-(\bx-\by)} = (\bv*\bw^\vee)_{\bx-\by}.
\end{equation}
\noindent Hence,
\begin{align*}
M_\bv M_\bw = 0&\iff \bv * \bw^\vee = {\bf 0}\\
&\iff \widehat{\bv * \bw^\vee} = {\bf 0}\\
&\iff \widehat{\bv}_\bx\widehat{\bw^\vee}_\bx = 0\text{ for all $\bx\in \Z_n^\ell$}\\
&\iff \widehat{\bv}_\bx\widehat{\bw}_{-\bx} = 0\text{ for all $\bx\in \Z_n^\ell$}\\
&\iff \sup(\widehat{\bv}) \cap -\sup(\widehat{\bw}) = \emptyset.
\end{align*}
\end{proof}

We include for completeness some rank formulas that use the circulant structure established in Theorem~\ref{thm_nadics_circulant_block}.
\begin{lemma}
\label{lemma_rank_circulant_matrix}
Let $C$ be the $n \times n$ circulant matrix with first row $(c_0,c_{n-1},c_{n-2},\dots,c_2,c_1)$. Then ${\sf rank}(C)=n-\deg\left(\gcd\left(\sum_{i=0}^{n-1}c_ix^i,x^n-1\right)\right)$.
\end{lemma}

\begin{theorem}
\label{thm_rank_nadic_matrix_l1}
Let $\ell=1$ and suppose that $M=\sum_{i=0}^{{\sf wt}(\sigma_M)-1}M_{\mathbf{a}_i}$ is a binary $n\times n$ $n$-adic matrix, where each $M_{\mathbf{a}_i}$ is the $n\times n$ $n$-adic permutation matrix with a one in the $a_i$th position of its signature row. Then
\begin{equation}
\label{eq_rank_nadic_matrix_l1}
{\sf rank}(M)=n-\deg\left(\gcd\left(\sum_{i=0}^{{\sf wt}(\sigma_M)-1}x^{a_i-a_0},x^n-1\right)\right),
\end{equation}
where $\gcd$ is computed in $\mathbb{F}_2[x]$.
\end{theorem}
\begin{proof}
Notice that $M$ can be rewritten as
\begin{equation*}
M = \sum_{i=0}^{{\sf wt}(\sigma_M)-1}M_{\mathbf{a}_i} = M_{\mathbf{a}_0}\left(\sum_{i=0}^{{\sf wt}(\sigma_M)-1}M_{\mathbf{a}_0}^{-1}M_{\mathbf{a}_i}\right) = M_{\mathbf{a}_0}B.
\end{equation*}
By Theorem~\ref{thm_nadics_circulant_block}, $M_{\mathbf{a}_0}^{-1}M_{\mathbf{a}_i}$ is a circulant permutation matrix described by the linear permutation polynomial $x+(a_i-a_0)$ for each $i\in[{\sf wt}(\sigma_M)]$, so $B$ is a circulant matrix.
By the isomorphism between the algebra of $n\times n$ circulant matrices over $\mathbb{F}_2$ and the quotient ring $\mathbb{F}_2[x]/(x^n-1)$, the circulant matrix $M_{\mathbf{a}_0}^{-1}M_{\mathbf{a}_i}$ is represented by $x^{a_i-a_0}$ and $B$ is given by $f_B(x)=\sum_{i=0}^{{\sf wt}(\sigma_M)-1}x^{a_i-a_0}$ in the quotient ring.
By Lemma \ref{lemma_rank_circulant_matrix}, ${\sf rank}(B)=n-\deg(\gcd(f_B(x),x^n-1))$.
Since $M_{\mathbf{a}_0}$ has full rank, we have ${\sf rank}(M)={\sf rank}(M_{\mathbf{a}_0}B)={\sf rank}(B)$ and we complete the proof.
\end{proof}

\begin{corollary}
\label{cor_invertibility_characterization}
Let $M=M_{\mathbf{a}_0}B$ be as in Theorem~\ref{thm_rank_nadic_matrix_l1}. Then $M$ is invertible if and only if $\gcd(f_B(x),x^n-1)=1$.
\end{corollary}
\begin{proof}
This is easy to see from Theorem~\ref{thm_rank_nadic_matrix_l1}.
\end{proof}

Unfortunately, the rank formula \eqref{eq_rank_nadic_matrix_l1} in Theorem~\ref{thm_rank_nadic_matrix_l1} proposed for $\ell=1$ does not generalize for larger values of $\ell$.
Inspired by the observation in Remark \ref{remark_nadics_kronecker}, a strategy that makes this formula work in each lift step is to take Kronecker products of $n$-adic matrices.
\begin{theorem}
\label{thm_rank_nadic_matrix_kronecker_any_l}
Let $\ell\geq1$ and suppose that $M=M_{\mathbf{x}_0}\otimes M_{\mathbf{x}_1}\otimes M_{\mathbf{x}_2}\otimes\cdots\otimes M_{\mathbf{x}_{\ell-1}}$, where $M_{\mathbf{x}_k}=\sum_{i=0}^{{\sf wt}(\sigma_{M_{\mathbf{x}_k}})-1}M_{\mathbf{a}_{k,i}}$ is a binary $n_k\times n_k$ $n_k$-adic matrix and where each $M_{\mathbf{a}_{k,i}}$ has a one in the $a_{k,i}$th position of its signature row. Then
\begin{equation}
\label{eq_rank_nadic_matrix_kronecker_any_l}
{\sf rank}(M)=\prod_{k=0}^{\ell-1} \left[n_k-\deg\left(\gcd\left(\sum_{i=0}^{{\sf wt}(\sigma_{M_{\mathbf{x}_k}})-1}x^{a_{k,i}-a_{k,0}},x^{n_k}-1\right)\right)\right],
\end{equation}
where $\gcd$ is computed in $\mathbb{F}_2[x]$.
\end{theorem}
\begin{proof}
This follows from the fact that $\mathsf{rank}(A\otimes B)=\mathsf{rank}(A)\mathsf{rank}(B)$ and Theorem~\ref{thm_rank_nadic_matrix_l1}.
\end{proof}

\begin{remark}
\label{remark_kronecker_nadics}
Notice that the matrix $M$ in Theorem~\ref{thm_rank_nadic_matrix_kronecker_any_l} has dimensions $\prod_{k=0}^{\ell-1}n_k\times\prod_{k=0}^{\ell-1}n_k$. If we take all $n_k$'s to be equal, then the dimensions are $n^\ell\times n^\ell$.
\end{remark}

\section{Girth Analysis}\label{sec:girth_analysis_nadics}

In this section, we explore girth upper bounds of $n$-adic and quasi-$n$-adic codes, as well as codes constructed by combining $n$-adic and block-circulant permutation matrices.

\subsection{$n$-adic Codes}
\label{subsec:counting_cycles_single_nadics}

Now that we understand the underlying structure of $n$-adic permutation matrices, let us explore girth upper bounds of $n$-adic codes.

Consider an $N\times N$ $n$-adic matrix $M$ over $\mathbb{F}_2$, where $N=n^\ell$. Suppose that its signature row $\sigma(M)$ has weight $\omega$ and that ${\sf supp}(\sigma(M))=\{a_0,a_1,a_2,\dots,a_{\omega-1}\}\subseteq[N]$. Then we can write $M$ as a summation of $\omega$ $N\times N$ $n$-adic permutation matrices
\begin{equation}
\label{parity_check_matrix_single_nadics}
M=M_{\mathbf{a}_0}+M_{\mathbf{a}_1}+M_{\mathbf{a}_2}+\cdots+M_{\mathbf{a}_{\omega-1}}.
\end{equation}
If $\omega=1$, then $M=M_{\mathbf{a}_0}$, so its Tanner graph is acyclic.
If $\omega\geq2$, the Tanner graph has cycles and its girth is upper bounded.
In the dyadic case ($n=2$), it was shown that the girth of a dyadic code is upper bounded by 4 when $\omega\geq2$~\cite{gfmmp26a}. By increasing $n$, it is possible to attain a larger girth.
\begin{theorem}
\label{thm_girth_upper_bound_single_nadics}
Let $M$ be an $N\times N$ $n$-adic matrix as in~\eqref{parity_check_matrix_single_nadics}. Then the following holds.
\begin{enumerate}[label=(\arabic*)]
\item If $\omega\geq2$, then $\text{girth}(M)\leq2n$.
\item If $\omega\geq6$, then $\text{girth}(M)\leq12$.
\end{enumerate}
\end{theorem}
\begin{proof}
To show (1), it is enough to prove the bound for the case $\omega=2$. Let $M=M_{\mathbf{a}_0}+M_{\mathbf{a}_1}$. Using the TBC walk analysis in \cite{gfmmp26a}, let $W=[\mathbf{a}_0,\mathbf{a}_1]$ be the 2-cycle in the protograph with edges $e_{\mathbf{a}_0}$ and $e_{\mathbf{a}_1}$ corresponding to the matrices $M_{\mathbf{a}_0}$ and $M_{\mathbf{a}_1}$, respectively. Generalizing the notion of permutation shift in Lemma 4.4 in \cite{gfmmp26a} for the $n$-adic case, let $\mathbf{s}_W=\mathbf{a}_1-\mathbf{a}_0$ be the permutation shift of $W$. If $\mathbf{s}_W$ is nonzero, let $k$ be its order in $\mathbb{Z}_n^\ell$. Traversing $W$ $k$ times gives a TBC walk with permutation shift $k\mathbf{s}_W=\mathbf{0}$ and the block-circulant product
\begin{equation}
\label{eq_product_to_obtain_cycles_nadics}
\underbrace{M_{\mathbf{a}_0}M_{\mathbf{a}_1}^{\top}M_{\mathbf{a}_0}M_{\mathbf{a}_1}^{\top}\cdots M_{\mathbf{a}_0}M_{\mathbf{a}_1}^{\top}}_{k\text{ times}}=M_{k\mathbf{s}_W}^{\text{circ}}=M_{\mathbf{0}}^{\text{circ}}=I_{n^\ell}
\end{equation}
translates to having a $2k$-cycle in the Tanner graph. Since the largest possible order of an element in $\mathbb{Z}_n$ is $n$, the result follows.

The proof of (2) follows a similar argument.
\end{proof}

\begin{remark}
The generalization of the notion of permutation shift in the proof of Theorem~\ref{thm_girth_upper_bound_single_nadics} follows naturally from Theorems \ref{thm_linear_structure_nadics} and \ref{thm_nadics_circulant_block}.
Notice that the product $M_{\mathbf{a}_0}M_{\mathbf{a}_1}^{\top}=M_{\mathbf{a}_0}M_{\mathbf{a}_1}$ is the block-circulant matrix with sequence of linear permutation polynomials ${\left(x+\left(a_{1,\ell-z}-a_{0,\ell-z}\right)\right)}_{1\leq z\leq\ell}$, where $\mathbf{a}_i=(a_{i,0},a_{i,1},a_{i,2},\dots,a_{i,\ell-1})\in\mathbb{Z}_n^\ell$ for $i\in\{0,1\}$.
Taking this product $k$ times, we obtain the sequence ${\left(x+k\left(a_{1,\ell-z}-a_{0,\ell-z}\right)\right)}_{1\leq z\leq\ell}={\left(x\right)}_{1\leq z\leq\ell}$, which is how we obtain the $N\times N$ identity matrix on the right side of \eqref{eq_product_to_obtain_cycles_nadics}.
As an extension of the work in \cite{gfmmp26a}, this generalization of the notion of permutation shift can also be used to derive efficient, implementable methods to enumerate and control short cycles in the Tanner graphs of $n$-adic and quasi-$n$-adic codes. This is left for future work.
\end{remark}

\subsection{Quasi-$n$-adic Codes}
\label{subsec:counting_cycles_quasi_nadics}

Let $\mathcal{C}$ be a protograph-based LDPC code with parity-check matrix $H$ given by
\begin{equation}
\label{parity_check_matrix_nadics}
H=\left[\begin{matrix} M_{\mathbf{x}_{0,0}}&M_{\mathbf{x}_{0,1}}&\cdots&M_{\mathbf{x}_{0,n_v-1}} \\ M_{\mathbf{x}_{1,0}}&M_{\mathbf{x}_{1,1}}&\cdots&M_{\mathbf{x}_{1,n_v-1}} \\ \vdots&\vdots&\ddots&\vdots \\ M_{\mathbf{x}_{n_c-1,0}}&M_{\mathbf{x}_{n_c-1,1}}&\cdots&M_{\mathbf{x}_{n_c-1,n_v-1}}\end{matrix}\right].
\end{equation}

\begin{theorem}
\label{thm_nxn_nadic_girth_upperbound_12}
Let $\mathcal{C}$ be a protograph-based code with parity-check matrix $H$ as in~\eqref{parity_check_matrix_nadics}. If $n_c\geq2$ and $n_v\geq3$, then $\text{girth}(H)\leq12$.
\end{theorem}
\begin{proof}
Consider any $2\times3$ submatrix
\begin{equation*}
\left[\begin{matrix}M_{\mathbf{a}}&M_{\mathbf{b}}&M_{\mathbf{c}}\\M_{\mathbf{d}}&M_{\mathbf{e}}&M_{\mathbf{f}}\end{matrix}\right]
\end{equation*}
of $H$ and let ${\left((n-1)x+k_{\ell-z}\right)}_{1\leq z\leq\ell}$ be the sequence of linear permutation polynomials corresponding to the $n$-adic permutation matrix $M_{\mathbf{k}}$ having a one in the $k$th position of its signature row, and where $\mathbf{k}=(k_0,k_1,k_2,\dots,k_{\ell-1})\in\mathbb{Z}_n^\ell$.
Consider the TBC walk in the protograph given by $W=[e_{\mathbf{a}}, \allowbreak e_{\mathbf{d}},\allowbreak e_{\mathbf{f}}, \allowbreak e_{\mathbf{c}}, \allowbreak e_{\mathbf{b}}, \allowbreak e_{\mathbf{e}}, \allowbreak e_{\mathbf{d}}, \allowbreak e_{\mathbf{a}}, \allowbreak e_{\mathbf{c}}, \allowbreak e_{\mathbf{f}}, \allowbreak e_{\mathbf{e}}, \allowbreak e_{\mathbf{b}}]$, where $e_{\mathbf{k}}$ is the edge associated to $M_{\mathbf{k}}$.
By Theorem~\ref{thm_nadics_circulant_block}, the product
\begin{equation}
\label{eq_product_to_obtain_cycles_quasinadics}
M_{\mathbf{b}}^{\top} M_{\mathbf{e}} M_{\mathbf{f}}^{\top} M_{\mathbf{c}} M_{\mathbf{a}}^{\top} M_{\mathbf{d}} M_{\mathbf{e}}^{\top} M_{\mathbf{b}} M_{\mathbf{c}}^{\top} M_{\mathbf{f}} M_{\mathbf{d}}^{\top} M_{\mathbf{a}}
\end{equation}
determined by $W$ is a block-circulant permutation matrix where each nonzero block is again a block-circulant permutation matrix. Moreover, applying Theorem~\ref{thm_nadics_circulant_block}, we get the sequence
\begin{equation*}
{\left(x+\left(b_z-e_z+f_z-c_z+a_z-d_z+e_z-b_z+c_z-f_z+d_z-a_z\right)\right)}_{1\leq z\leq\ell}={\left(x\right)}_{1\leq z\leq\ell}.
\end{equation*}
This means that the product in \eqref{eq_product_to_obtain_cycles_quasinadics} is equal to $I_{n^\ell}$ and translates to having a 12-cycle in the Tanner graph.
\end{proof}

In \cite{gfmmp26a}, we argued that in a quasi-dyadic code ($n=2$), it is not possible to exceed girth 8. This upper bound is a consequence of having a $2\times2$ all-one submatrix in the protograph. With an increase in the value of $n$, the upper bound in Theorem~\ref{thm_nxn_nadic_girth_upperbound_12} is attainable.

\begin{example}
If we take $n=3$ and $\ell=4$, then the matrix
\begin{equation*}
H = \left[\begin{matrix}M_{\mathbf{0}}&M_{\mathbf{0}}&M_{\mathbf{0}}&M_{\mathbf{0}}&M_{\mathbf{0}}&M_{\mathbf{0}}&M_{\mathbf{0}}&M_{\mathbf{0}} \\ M_{\mathbf{0}}&M_{\mathbf{1}}&M_{\mathbf{3}}&M_{\mathbf{9}}&M_{\mathbf{13}}&M_{\mathbf{27}}&M_{\mathbf{41}}&M_{\mathbf{69}}\end{matrix}\right],
\end{equation*}
viewed as a parity-check matrix, yields a code with girth 12 and parameters $[648,487,6]$.
\end{example}

\subsection{Combining $n$-adic and block-circulant matrices}
\label{subsec:combining_nadics_ncircs}

By Theorem~\ref{thm_nadics_circulant_block}, the product of two $n$-adic permutation matrices is a block-circulant permutation matrix.
The argument considers the two sequences of linear permutation polynomials and the composition of the polynomials corresponding to each of the $\ell$ lifts.
The same argument can be used to show that the product of two block-circulant permutation matrices is a block-circulant permutation matrix, and that the product of an $n$-adic permutation matrix and a block-circulant permutation matrix is an $n$-adic permutation matrix.
This \emph{closedness} and the simplicity of the underlying structure of $n$-adic and block-circulant permutation matrices make it reasonable to combine them when constructing linear codes.

Let $\mathcal{C}$ be a protograph-based LDPC code with parity-check matrix $H$ given by
\begin{equation}
\label{parity_check_matrix_nadics_and_ncircs}
H=\left[\begin{matrix} H_{0,0}&H_{0,1}&\cdots&H_{0,n_v-1} \\ H_{1,0}&H_{1,1}&\cdots&H_{1,n_v-1} \\ \vdots&\vdots&\ddots&\vdots \\ H_{n_c-1,0}&H_{n_c-1,1}&\cdots&H_{n_c-1,n_v-1}\end{matrix}\right],
\end{equation}
where $H_{i,j}$ is either an $n$-adic permutation matrix $M_{\mathbf{x}_{i,j}}$ or a block-circulant permutation matrix $C_{\mathbf{x}_{i,j}}^{\text{circ}}$ for each $i\in[n_c]$ and $j\in[n_v]$.
If $H_{i,j}=M_{\mathbf{x}_{i,j}}$, we say that $H_{i,j}$ is of type $\mathsf M$, and if $H_{i,j}=C_{\mathbf{x}_{i,j}}^{\text{circ}}$, we say that it is of type $\mathsf C$.

Similarly to the proof of Theorem~\ref{thm_nxn_nadic_girth_upperbound_12}, consider any $2\times3$ submatrix
\begin{equation*}
\left[\begin{matrix}H_a&H_b&H_c\\H_d&H_e&H_f\end{matrix}\right]
\end{equation*}
of $H$.
Since $H_i$ can be either of type $\mathsf M$ or type $\mathsf C$ for each $i$, there are $2^6=64$ possible arrangements for a $2\times3$ submatrix of $H$.
Out of these 64 options, there are 13 that are not permutation equivalent to any other, and these are
\begin{multicols}{4}
\noindent
\begin{align*}
T_{1}=&\left[\begin{matrix} {\mathsf M} & {\mathsf M} & {\mathsf M} \\ {\mathsf M} & {\mathsf M} & {\mathsf M} \end{matrix}\right], \\
T_{2}=&\left[\begin{matrix} {\mathsf M} & {\mathsf M} & {\mathsf M} \\ {\mathsf M} & {\mathsf M} & {\mathsf C} \end{matrix}\right], \\
T_{3}=&\left[\begin{matrix} {\mathsf M} & {\mathsf M} & {\mathsf M} \\ {\mathsf M} & {\mathsf C} & {\mathsf C} \end{matrix}\right], \\
T_{4}=&\left[\begin{matrix} {\mathsf M} & {\mathsf M} & {\mathsf M} \\ {\mathsf C} & {\mathsf C} & {\mathsf C} \end{matrix}\right], \\
T_{5}=&\left[\begin{matrix} {\mathsf M} & {\mathsf M} & {\mathsf C} \\ {\mathsf M} & {\mathsf M} & {\mathsf C} \end{matrix}\right], \\
T_{6}=&\left[\begin{matrix} {\mathsf M} & {\mathsf M} & {\mathsf C} \\ {\mathsf M} & {\mathsf C} & {\mathsf M} \end{matrix}\right], \\
T_{7}=&\left[\begin{matrix} {\mathsf M} & {\mathsf M} & {\mathsf C} \\ {\mathsf M} & {\mathsf C} & {\mathsf C} \end{matrix}\right], \\
T_{8}=&\left[\begin{matrix} {\mathsf M} & {\mathsf M} & {\mathsf C} \\ {\mathsf C} & {\mathsf C} & {\mathsf M} \end{matrix}\right], \\
T_{9}=&\left[\begin{matrix} {\mathsf M} & {\mathsf M} & {\mathsf C} \\ {\mathsf C} & {\mathsf C} & {\mathsf C} \end{matrix}\right], \\
T_{10}=&\left[\begin{matrix} {\mathsf M} & {\mathsf C} & {\mathsf C} \\ {\mathsf M} & {\mathsf C} & {\mathsf C} \end{matrix}\right], \\
T_{11}=&\left[\begin{matrix} {\mathsf M} & {\mathsf C} & {\mathsf C} \\ {\mathsf C} & {\mathsf M} & {\mathsf C} \end{matrix}\right], \\
T_{12}=&\left[\begin{matrix} {\mathsf M} & {\mathsf C} & {\mathsf C} \\ {\mathsf C} & {\mathsf C} & {\mathsf C} \end{matrix}\right], \\
T_{13}=&\left[\begin{matrix} {\mathsf C} & {\mathsf C} & {\mathsf C} \\ {\mathsf C} & {\mathsf C} & {\mathsf C} \end{matrix}\right].
\end{align*}
\end{multicols}
\noindent Each of these types upper bounds the girth of $H$ to either 8 or 12. Notice that Theorem~\ref{thm_nxn_nadic_girth_upperbound_12} addresses the case $T_1$.
\begin{theorem}
\label{thm_nxn_nadic_ncirc_girth_upperbound_12}
Let $\mathcal{C}$ be a protograph-based code with parity-check matrix $H$ as in~\eqref{parity_check_matrix_nadics_and_ncircs}. If $n_c\geq2$ and $n_v\geq3$, then $\text{girth}(H)\leq8$ if $H$ has a $2\times3$ submatrix equivalent to $T_i$ with $i\in\{2,3,6,7,9,11,12\}$, and $\text{girth}(H)\leq12$ if $H$ has a $2\times3$ submatrix equivalent to $T_j$ with $j\in\{1,4,5,8,10,13\}$.
\end{theorem}
\begin{proof}
For space constraints, we only consider the case $T_4$, but the arguments for the other cases are similar. Suppose that $H$ has a $2\times3$ submatrix equivalent to $T_4$. Then $H$ has a submatrix equivalent to
\begin{equation*}
\left[\begin{matrix}M_{\mathbf{a}}&M_{\mathbf{b}}&M_{\mathbf{c}}\\C_{\mathbf{d}}^{\text{circ}}&C_{\mathbf{e}}^{\text{circ}}&C_{\mathbf{f}}^{\text{circ}}\end{matrix}\right].
\end{equation*}
For $\mathbf{k}=(k_0,k_1,k_2,\dots,k_{\ell-1})\in\{\mathbf{a},\mathbf{b},\mathbf{c}\}$, the sequence of linear permutation polynomials corresponding to $M_{\mathbf{k}}$ is ${\left((n-1)x+k_{\ell-z}\right)}_{1\leq z\leq\ell}$, while for $\mathbf{k}\in\{\mathbf{d},\mathbf{e},\mathbf{f}\}$, the sequence of linear permutation polynomials corresponding to $C_{\mathbf{k}}^{\text{circ}}$ is ${\left(x+k_{\ell-z}\right)}_{1\leq z\leq\ell}$. Consider the TBC walk in the protograph given by $W=[e_{\mathbf{a}}, \allowbreak e_{\mathbf{d}},\allowbreak e_{\mathbf{f}}, \allowbreak e_{\mathbf{c}}, \allowbreak e_{\mathbf{b}}, \allowbreak e_{\mathbf{e}}, \allowbreak e_{\mathbf{d}}, \allowbreak e_{\mathbf{a}}, \allowbreak e_{\mathbf{c}}, \allowbreak e_{\mathbf{f}}, \allowbreak e_{\mathbf{e}}, \allowbreak e_{\mathbf{b}}]$, where $e_{\mathbf{k}}$ is the edge associated to either $M_{\mathbf{k}}$ or $C_{\mathbf{k}}^{\text{circ}}$.
The product
\begin{equation}
\label{eq_product_to_obtain_cycles_quasinadicsncircs}
M_{\mathbf{b}}^{\top} C_{\mathbf{e}}^{\text{circ}} {C_{\mathbf{f}}^{\text{circ}}}^{\top} M_{\mathbf{c}} M_{\mathbf{a}}^{\top} C_{\mathbf{d}}^{\text{circ}} {C_{\mathbf{e}}^{\text{circ}}}^{\top} M_{\mathbf{b}} M_{\mathbf{c}}^{\top} C_{\mathbf{f}}^{\text{circ}} {C_{\mathbf{d}}^{\text{circ}}}^{\top} M_{\mathbf{a}}
\end{equation}
determined by $W$ is the $n^{\ell}\times n^{\ell}$ identity matrix $I_{n^{\ell}}=C_{\mathbf{0}}^{\text{circ}}$ since the composition of the polynomials in each level gives the sequence ${\left(x\right)}_{1\leq z\leq\ell}$.
This translates to having a 12-cycle in the Tanner graph, so $\text{girth}(H)\leq12$.
\end{proof}

Equation \eqref{eq_product_to_obtain_cycles_quasinadics} was used in Theorem~\ref{thm_nxn_nadic_girth_upperbound_12} to detect 12-cycles in the Tanner graph.
This is a consequence of obtaining the identity matrix in the product of 12 (an even number) $n$-adic permutation matrices imposed by some TBC walk $W$, since it has fixed points.
In Theorem~\ref{thm_nxn_nadic_ncirc_girth_upperbound_12}, since we possibly have a combination of both $n$-adic and block-circulant permutation matrices in $H$, the product determined by some TBC walk $W$ can be either a block-circulant or an $n$-adic permutation matrix.
In the former case, cycles are detected when the product is the identity matrix.
In the latter case, we use Theorem~\ref{thm_nadic_fixed_points_general}, or Corollary~\ref{cor_nadic_no_fixed_points}, to check if the $n$-adic permutation matrix has fixed points, in which case cycles are detected.

\section{New Code Constructions from $n$-adic Matrices}
\label{sec:generalization}

In this section, we propose different construction strategies involving $n$-adic matrices.

\subsection{Noncommutativity of $n$-adics (Construction A)}
\label{nadics_construction_A}

In \cite{bbbcs26}, the authors propose a strategy to construct a parity-check matrix $H\in\mathbb{F}_2^{2^\ell w\times2^\ell u}$ using dyadic permutation matrices. We can think about this as lifting a $w\times u$ all-one protograph using dyadic permutation matrices. This parity-check matrix satisfies the orthogonality condition $HH^{\top}=\boldzero$, so the linear codes obtained using this approach are dual-containing. The proof of this condition relies on the commutativity of dyadic matrices, a condition that is not satisfied by $n$-adic matrices in general, as discussed in Theorem 3.5 in \cite{mpk24}. To propose a similar construction that works for $n$-adic matrices, we first explore when $n$-adic permutation matrices commute.

Let $\mathcal{M}_{n,\ell}$ be the set of binary $n$-adic permutation matrices of size $n^\ell\times n^\ell$ and let
\begin{equation*}
C_{\mathcal{M}_{n,\ell}}\left(M_{\mathbf{a}}\right)=\left\{M_{\mathbf{b}}\in \mathcal{M}_{n,\ell}\mid M_{\mathbf{a}}M_{\mathbf{b}}=M_{\mathbf{b}}M_{\mathbf{a}}\right\}
\end{equation*}
denote the centralizer of $M_{\mathbf{a}}$, the collection of all the elements $M_{\mathbf{b}}\in\mathcal{M}_{n,\ell}$ that commute with $M_{\mathbf{a}}$.

\begin{theorem}
\label{thm_centralizer_nadic}
Let $M_{\mathbf{a}}$ be the $n$-adic permutation matrix of size $N\times N$ with a one in the $a$th position of its signature row. Then
\begin{equation}
\label{equation_cardinality_centralizer}
\left|C_{\mathcal{M}_{n,\ell}}\left(M_{\mathbf{a}}\right)\right|=\prod_{k=0}^{\ell-1}s_{2,2a_k,n}=\begin{cases}2^\ell,&\text{if $n$ is even,} \\ 1,&\text{if $n$ is odd.}\end{cases}
\end{equation}
\end{theorem}
\begin{proof}
Let $M_{\mathbf{a}}$ and $M_{\mathbf{b}}$ be the $n$-adic permutation matrices of size $N\times N$ with a one in the $a$th and $b$th positions of their signature rows, respectively, and let $\mathbf{a}=(a_0,a_1,a_2,\dots,a_{\ell-1})$ and $\mathbf{b}=(b_0,b_1,b_2,\dots,b_{\ell-1})$. By Theorems \ref{thm_linear_structure_nadics} and \ref{thm_nadics_circulant_block}, the sequences of linear permutation polynomials describing the products $M_{\mathbf{a}}M_{\mathbf{b}}$ and $M_{\mathbf{b}}M_{\mathbf{a}}$ are ${\left(x+b_{\ell-k}-a_{\ell-k}\right)}_{1\leq k\leq\ell}$ and ${\left(x+a_{\ell-k}-b_{\ell-k}\right)}_{1\leq k\leq\ell}$, respectively.
To satisfy $M_{\mathbf{a}}M_{\mathbf{b}}=M_{\mathbf{b}}M_{\mathbf{a}}$, we require $b_{\ell-k}-a_{\ell-k}=a_{\ell-k}-b_{\ell-k}\mod n$, or equivalently, $2b_{\ell-k}=2a_{\ell-k}\mod n$, for $k\in[\ell]$.
By Lemma~\ref{lemma_solutions_ax_equal_b_mod_n}, this equation has $s_{2,2a_{\ell-k},n}$ solutions for each $k\in[\ell]$.
Moreover, we have that for all $k\in[\ell]$, $s_{2,2a_{\ell-k},n}=2$ if $n$ is even, and $s_{2,2a_{\ell-k},n}=1$ if $n$ is odd.
This concludes the proof.
\end{proof}
For two sets $S_1$ and $S_2$, let $S_1\times S_2$ denote their Cartesian product. We have the following characterization for the centralizer of an $n$-adic permutation matrix $M_{\mathbf{a}}$.
\begin{theorem}
\label{thm_centralizer_n_even_odd}
Let $M_{\mathbf{a}}$ be the $n$-adic permutation matrix of size $N\times N$ with a one in the $a$th position of its signature row. If $n$ is even, then $C_{\mathcal{M}_{n,\ell}}\left(M_{\mathbf{a}}\right)=\left\{M_{\mathbf{b}}\,\middle|\,\mathbf{b}\in\bigtimes_{k=0}^{\ell-1}\left\{a_k,a_k+\frac{n}{2}\right\}\right\}$.
If $n$ is odd, then $C_{\mathcal{M}_{n,\ell}}\left(M_{\mathbf{a}}\right)=\left\{M_{\mathbf{a}}\right\}$.
\end{theorem}
\begin{proof}
If $n$ is even, then $s_{2,2a_{\ell-k},n}=2$ for each $k\in[\ell]$. Moreover, the two solutions of the equation $2b_{\ell-k}=2a_{\ell-k}$ are given by $b_{\ell-k}=a_{\ell-k}$ and $b_{\ell-k}=a_{\ell-k}+\frac{n}{2}$. Hence, $M_{\mathbf{a}}M_{\mathbf{b}}=M_{\mathbf{b}}M_{\mathbf{a}}$ if and only if $\mathbf{b}\in\bigtimes_{k=0}^{\ell-1}\left\{a_k,a_k+\frac{n}{2}\right\}$.
If $n$ is odd, then $s_{2,2a_{\ell-k},n}=1$ for each $k\in[\ell]$. The only solution of the equation $2b_{\ell-k}=2a_{\ell-k}$ is given by $b_{\ell-k}=a_{\ell-k}$. This implies that $\mathbf{b}=\mathbf{a}$, so the only element in $C_{\mathcal{M}_{n,\ell}}\left(M_{\mathbf{a}}\right)$ is $M_{\mathbf{a}}$.
\end{proof}

\begin{lemma}
\label{lemma_centralizer_commutative}
Let $n$ be even. Then any two elements of $C_{\mathcal{M}_{n,\ell}}\left(M_{\mathbf{a}}\right)$ commute.
\end{lemma}
\begin{proof}
By the proof of Theorem~\ref{thm_centralizer_nadic}, two $n$-adic permutation matrices $M_{\mathbf{b}}$ and $M_{\mathbf{c}}$ commute if and only if $2\mathbf{b}=2\mathbf{c}$ in $\mathbb{Z}_n^\ell$. If $M_{\mathbf{b}},M_{\mathbf{c}}\in C_{\mathcal{M}_{n,\ell}}\left(M_{\mathbf{a}}\right)$, then $2\mathbf{b}=2\mathbf{a}=2\mathbf{c}$, so $M_{\mathbf{b}}$ and $M_{\mathbf{c}}$ commute.
\end{proof}

Now that we know $C_{\mathcal{M}_{n,\ell}}\left(M_{\mathbf{a}}\right)$ for a fixed ${\mathbf{a}}$, we propose our Construction A. The parity-check matrix $H\in\mathbb{F}_2^{n^\ell w\times n^\ell u}$ of a quasi-$n$-adic code is constructed using $n$-adic permutation matrices in the following way.
\begin{itemize}
\item Fix $n$ (even) and $\ell$, and choose $a\in\left[n^\ell\right]$.
\item Select the $u=\prod_{k=0}^{\ell-1}s_{2,2a_k,n}$ distinct $n$-adic permutation matrices $M_{\mathbf{b}_0},M_{\mathbf{b}_1},\dots,M_{\mathbf{b}_{u-1}}$ in $C_{\mathcal{M}_{n,\ell}}\left(M_{\mathbf{a}}\right)$ to form the first block-row of $H$:
\begin{equation*}
h_0=\left[\begin{matrix}M_{\mathbf{b}_0}&M_{\mathbf{b}_1}&M_{\mathbf{b}_2}&\cdots&M_{\mathbf{b}_{u-1}}\end{matrix}\right].
\end{equation*}
\item Select $w\leq u$ distinct shift values $s_0,s_1,\dots,s_{w-1}\in[u]$ with $s_0=0$.
\item For each $i\in[w]$, define
\begin{equation*}
h_i=\left[\begin{matrix}D_{{\mathbf{i}},{\mathbf{0}}}&D_{{\mathbf{i}},{\mathbf{1}}}&D_{{\mathbf{i}},{\mathbf{2}}}&\cdots&D_{{\mathbf{i}},{\mathbf{u-1}}}\end{matrix}\right],
\end{equation*}
where $D_{{\mathbf{i}},{\mathbf{j}}}=M_{{\mathbf{b}_{\mathbf{j}\oplus\mathbf{s}_i}}}$
for $j\in[u]$, and where $\oplus$ denotes the bitwise addition.
\end{itemize}
\begin{theorem}
The parity-check matrix $H$ obtained using Construction A satisfies $HH^{\top}=\boldzero$. Moreover, if $\mathcal{C}$ is the corresponding linear code, then $d(\mathcal{C})\leq u$.
\end{theorem}

\begin{proof}
To show that $HH^{\top}=\boldzero$, it is enough to check that $h_ih_k^{\top}=\boldzero_{n^{\ell}}$ for all $i,k\in[w]$. First, let $i=k$. By Theorem~\ref{thm_nadics_circulant_block}, $MM^{\top}=I_{n^{\ell}}$ for any $n$-adic permutation matrix, so
\begin{equation*}
h_ih_i^{\top} = \sum_{j=0}^{u-1}D_{{\mathbf{i}},{\mathbf{j}}}D_{{\mathbf{i}},{\mathbf{j}}}^{\top} = \sum_{j=0}^{u-1}M_{{\mathbf{b}_{\mathbf{j}\oplus\mathbf{s}_i}}}M_{{\mathbf{b}_{\mathbf{j}\oplus\mathbf{s}_i}}}^{\top} = \sum_{j=0}^{u-1}I_{n^{\ell}} = uI_{n^{\ell}} = \boldzero_{n^{\ell}}
\end{equation*}
since $u$ is even (by~\eqref{equation_cardinality_centralizer}) and we are working over $\mathbb{F}_2$.

Now, consider $i\neq k$. Using the same argument as in Proposition 5 in \cite{bbbcs26}, let $\mathbf{c}=\mathbf{s}_i\oplus\mathbf{s}_k$.
Since $\mathbf{s}_i\neq\mathbf{s}_k$, it is clear that $\mathbf{c}\neq\mathbf{0}$.
Moreover, the map $\mathbf{j}\rightarrow\mathbf{j}\oplus\mathbf{c}$ has no fixed points and partitions the set $[u]$ into disjoint sets of the form $\{\mathbf{j},\mathbf{j}\oplus\mathbf{c}\}$.
Each of these sets gives two terms in $h_ih_k^{\top}$, specifically, $M_{{\mathbf{b}_{\mathbf{j}\oplus\mathbf{s}_i}}}M_{{\mathbf{b}_{\mathbf{j}\oplus\mathbf{s}_k}}}^{\top} + M_{{\mathbf{b}_{(\mathbf{j}\oplus\mathbf{c})\oplus\mathbf{s}_i}}}M_{{\mathbf{b}_{(\mathbf{j}\oplus\mathbf{c})\oplus\mathbf{s}_k}}}^{\top}$.
Using the fact that $M=M^{\top}$ for any $n$-adic permutation matrix and since the matrices $M_{\mathbf{b}_j}$, $j\in[u]$, commute because they belong to the same centralizer, we have
\begin{align*}
M_{{\mathbf{b}_{\mathbf{j}\oplus\mathbf{s}_i}}}M_{{\mathbf{b}_{\mathbf{j}\oplus\mathbf{s}_k}}}^{\top} + M_{{\mathbf{b}_{(\mathbf{j}\oplus\mathbf{c})\oplus\mathbf{s}_i}}}M_{{\mathbf{b}_{(\mathbf{j}\oplus\mathbf{c})\oplus\mathbf{s}_k}}}^{\top} &= M_{{\mathbf{b}_{\mathbf{j}\oplus\mathbf{s}_i}}}M_{{\mathbf{b}_{\mathbf{j}\oplus\mathbf{s}_k}}} + M_{{\mathbf{b}_{(\mathbf{j}\oplus\mathbf{s}_i\oplus\mathbf{s}_k)\oplus\mathbf{s}_i}}}M_{{\mathbf{b}_{(\mathbf{j}\oplus\mathbf{s}_i\oplus\mathbf{s}_k)\oplus\mathbf{s}_k}}} \\
& = M_{{\mathbf{b}_{\mathbf{j}\oplus\mathbf{s}_i}}}M_{{\mathbf{b}_{\mathbf{j}\oplus\mathbf{s}_k}}} + M_{{\mathbf{b}_{\mathbf{j}\oplus\mathbf{s}_k}}}M_{{\mathbf{b}_{\mathbf{j}\oplus\mathbf{s}_i}}} = 2M_{{\mathbf{b}_{\mathbf{j}\oplus\mathbf{s}_i}}}M_{{\mathbf{b}_{\mathbf{j}\oplus\mathbf{s}_k}}} = \boldzero_{n^{\ell}}.
\end{align*}
This means that the terms in the product $h_ih_k^{\top}$ cancel pairwise, so $h_ih_k^{\top}=\boldzero_{n^{\ell}}$ and therefore $HH^{\top}=\boldzero$. This also shows that every row of $H$ is a codeword, so $d(\mathcal{C})\leq u$.
\end{proof}

\begin{example}
\label{example_centralizer_Construction_A}
Let $n=4$ and $\ell=3$, and choose $a=0$. By Theorem~\ref{thm_centralizer_n_even_odd},
\begin{equation*}
C_{\mathcal{M}_{n,\ell}}\left(M_{\mathbf{0}}\right)=\left\{M_{\mathbf{b}}\mid {\mathbf{b}}\in\{{\mathbf{0}},{\mathbf{2}},{\mathbf{8}},{\mathbf{10}},{\mathbf{32}},{\mathbf{34}},{\mathbf{40}},{\mathbf{42}}\}\right\}.
\end{equation*}
If we take $u=2^3=8$, $w=2$, and $s_1=1$ in Construction A, we obtain
\begin{equation*}
H=\left[\begin{matrix}M_{{\mathbf{0}}}&M_{{\mathbf{2}}}&M_{{\mathbf{8}}}&M_{{\mathbf{10}}}&M_{{\mathbf{32}}}&M_{{\mathbf{34}}}&M_{{\mathbf{40}}}&M_{{\mathbf{42}}} \\ M_{{\mathbf{2}}}&M_{{\mathbf{8}}}&M_{{\mathbf{10}}}&M_{{\mathbf{32}}}&M_{{\mathbf{34}}}&M_{{\mathbf{40}}}&M_{{\mathbf{42}}}&M_{{\mathbf{0}}}\end{matrix}\right].
\end{equation*}
The parity-check matrix satisfies $HH^{\top}=\boldzero$ and gives a linear code with parameters $[512,400,2]$, girth 4, and $\mathcal{N}_4=512$.
The resulting CSS code has parameters $\llbracket512,288,2\rrbracket$.

We can increase the number of rows in this construction to try to match the resulting parameters with those of the $\mathcal{C}_A\llbracket512,160,4\rrbracket$ code in Table IX in \cite{bbbcs26}.
This code is obtained by lifting a $4\times8$ all-one protograph using dyadic permutation matrices, and has girth 4 and $\mathcal{N}_4=1536$ 4-cycles.
Consider the following constructions:
\begin{itemize}
\item $(s_1,s_2,s_3)=(1,2,3)$: $[512,352,2]$ linear code, $\llbracket512,192,2\rrbracket$ CSS code, $g=4$, $\mathcal{N}_4=3584$.
\item $(s_1,s_2,s_3)=(1,2,5)$: $[512,368,2]$ linear code, $\llbracket512,224,2\rrbracket$ CSS code, $g=4$, $\mathcal{N}_4=4608$.
\item $(s_1,s_2,s_3)=(1,3,4)$: $[512,368,2]$ linear code, $\llbracket512,224,2\rrbracket$ CSS code, $g=4$, $\mathcal{N}_4=4608$.
\item $(s_1,s_2,s_3)=(1,4,5)$: $[512,400,2]$ linear code, $\llbracket512,288,2\rrbracket$ CSS code, $g=4$, $\mathcal{N}_4=5632$.
\item $(s_1,s_2,s_3)=(2,3,7)$: $[512,368,2]$ linear code, $\llbracket512,224,2\rrbracket$ CSS code, $g=4$, $\mathcal{N}_4=4608$.
\item $(s_1,s_2,s_3)=(2,4,6)$: $[512,416,2]$ linear code, $\llbracket512,320,2\rrbracket$ CSS code, $g=4$, $\mathcal{N}_4=6656$.
\item $(s_1,s_2,s_3)=(3,4,7)$: $[512,400,2]$ linear code, $\llbracket512,288,2\rrbracket$ CSS code, $g=4$, $\mathcal{N}_4=5632$.
\end{itemize}
Any other $(s_1,s_2,s_3)$ with $s_1<s_2<s_3$ gives a code equal to a code in this list, with the same girth $g=4$, and at least the same number of 4-cycles $\mathcal{N}_4$.
For example, the codes with $(s_1,s_2,s_3)=(1,2,4)$ and $(s_1,s_2,s_3)=(1,2,5)$ are the same code (all the codewords in the basis of one code are in the other code); they give different code representations with 4864 and 4608 4-cycles, respectively.
\end{example}

\subsection{Self-orthogonality of $n$-adics (Construction B)}
\label{nadics_construction_B}

A second construction strategy was presented in \cite{bbbcs26}, where a parity-check matrix $H\in\mathbb{F}_2^{2^\ell\times2^\ell u}$ is constructed using weight-$v$ dyadic matrices for some odd $v$. This can be seen as lifting a $1\times u$ protograph with all entries equal to $v$ using dyadic permutation matrices. If $v=1$, then the protograph is all-one, and each dyadic matrix is a dyadic permutation matrix. When the number of block-columns $u$ is even, the authors showed that the linear codes are dual-containing. We generalize this construction using $n$-adic permutation matrices and also call it Construction B. First, consider the following result.
\begin{theorem}
\label{thm_centralizer_in_signature}
Let $n$ be even and $a\in\left[n^\ell\right]$. Let $S\subseteq C_{\mathcal{M}_{n,\ell}}(M_{\mathbf{a}})$ and set $\omega=|S|$. Then the matrix $M=M_{\mathbf{x}_0}+M_{\mathbf{x}_1}+\cdots+M_{\mathbf{x}_{\omega-1}}$, with $M_{\mathbf{x}_i}\in S$ for each $i\in[\omega]$, satisfies $M^2=\boldzero$ if $\omega$ is even, and $M^2=I_{n^{\ell}}$ if $\omega$ is odd.
\end{theorem}
\begin{proof}
Notice that, over $\mathbb{F}_2$,
\begin{align*}
M^2 &= {\left(M_{\mathbf{x}_0}+M_{\mathbf{x}_1}+\cdots+M_{\mathbf{x}_{\omega-1}}\right)}^{2} = \sum_{(i,j)\in[\omega]\times[\omega]}M_{\mathbf{x}_i}M_{\mathbf{x}_j} = \sum_{i=j}M_{\mathbf{x}_i}^{2} + \sum_{i\neq j}M_{\mathbf{x}_i}M_{\mathbf{x}_j} \\
&= \sum_{i=j}M_{\mathbf{x}_i}^{2} + \sum_{i<j}\left(M_{\mathbf{x}_i}M_{\mathbf{x}_j}+M_{\mathbf{x}_j}M_{\mathbf{x}_i}\right) = \sum_{i=j}M_{\mathbf{x}_i}^{2} + \sum_{i<j}2M_{\mathbf{x}_i}M_{\mathbf{x}_j} = \omega I_{n^{\ell}}+\boldzero = \omega I_{n^{\ell}}.
\end{align*}
Here, we used the fact that the elements of $S$ commute pairwise, as shown in Lemma~\ref{lemma_centralizer_commutative}. If $\omega$ is even, then $M^2=\boldzero$, and if $\omega$ is odd, then $M^2=I_{n^{\ell}}$.
\end{proof}

For Construction B, the parity-check matrix $H\in\mathbb{F}_2^{n^\ell\times n^\ell u}$ of a quasi-$n$-adic code is constructed using $n$-adic permutation matrices in the following way.
\begin{itemize}
\item Let $n$ be even and let $u\geq2$ be an integer.
\item Select $u$ $n^\ell\times n^\ell$ $n$-adic matrices $M_{\mathbf{x}_i}$ with odd weight $v\leq 2^{\ell}$ as in Theorem~\ref{thm_centralizer_in_signature}.
\item Define the parity-check matrix
\begin{equation*}
\label{construction_B}
H=\left[\begin{matrix}M_{\mathbf{x}_0} & M_{\mathbf{x}_1} & M_{\mathbf{x}_2} & \cdots & M_{\mathbf{x}_{u-1}}\end{matrix}\right].
\end{equation*}
\end{itemize}

\begin{theorem}
\label{thm_orthogonality_construction_B}
Let $H$ be the parity-check matrix obtained using Construction B and let $\mathcal{C}$ be the corresponding linear code. Then
\begin{enumerate}[label=(\arabic*)]
\item $H$ has full rank and $\mathcal{C}$ has dimension $n^{\ell}(u-1)$.
\item If $H$ has two distinct blocks $M_{\mathbf{x}_i}$ and $M_{\mathbf{x}_j}$ constructed using the same centralizer, then $\mathcal{C}$ has at least $2n^{\ell}$ codewords of weight $2v$. If the numbers of distinct blocks is $w$, then this number is at least $2\binom{w}{2}n^{\ell}$. In either case, the minimum distance of $\mathcal{C}$ satisfies $d(\mathcal{C})\leq2v$.
\item If $u$ is even, then $HH^{\top}=\boldzero$.
\end{enumerate}
\end{theorem}
\begin{proof}
(1) By Theorem~\ref{thm_centralizer_in_signature}, $M_{\mathbf{x}_0}^2=I_{n^{\ell}}$ since $v$ is odd, so $M_{\mathbf{x}_0}$ is invertible and
\begin{equation*}
H=\left[\begin{matrix}M_{\mathbf{x}_0} & M_{\mathbf{x}_1} & M_{\mathbf{x}_2} & \cdots & M_{\mathbf{x}_{u-1}}\end{matrix}\right] \sim \left[\begin{matrix}I_{n^{\ell}} & M_1 & M_2 & \cdots & M_{u-1}\end{matrix}\right].
\end{equation*}
This means that the rows of $H$ are linearly independent, so $H$ has full rank $n^{\ell}$.
Consequently, $\mathcal{C}$ has dimension $un^{\ell}-n^{\ell}=n^{\ell}(u-1)$.

(2) Suppose that $H$ has two distinct blocks $M_{\mathbf{x}_i}$ and $M_{\mathbf{x}_j}$ constructed using the same centralizer $C_{\mathcal{M}_{n,\ell}}\left(M_{\mathbf{a}}\right)$, where $a\in[n^{\ell}]$.
Following the same argument as in Theorem 1 in \cite{bbs25}, let $0\leq i<j\leq u-1$ and define the quasi-$n$-adic matrix $C=\left[\begin{matrix}C_0,C_1,C_2,\dots,C_{u-1}\end{matrix}\right]$ with
\begin{equation*}
C_k=\begin{cases}M_{\mathbf{x}_j},&\text{if }k=i, \\ M_{\mathbf{x}_i},&\text{if }k=j, \\ \boldzero_{n^{\ell}},&\text{otherwise}.\end{cases}
\end{equation*}
Then
\begin{equation*}
HC^{\top} = M_{\mathbf{x}_i}C_i^{\top} + M_{\mathbf{x}_j}C_j^{\top} = M_{\mathbf{x}_i}M_{\mathbf{x}_j}^{\top} + M_{\mathbf{x}_j}M_{\mathbf{x}_i}^{\top} = M_{\mathbf{x}_i}M_{\mathbf{x}_j} + M_{\mathbf{x}_j}M_{\mathbf{x}_i} = 2M_{\mathbf{x}_i}M_{\mathbf{x}_j} = \boldzero_{n^{\ell}}
\end{equation*}
since $M_{\mathbf{x}_i}$ and $M_{\mathbf{x}_j}$ are commuting $n$-adic matrices (they are constructed using $n$-adic permutation matrices in the same centralizer).
This means that each of the $n^{\ell}$ rows of $C$ is a weight-$2v$ codeword of $\mathcal{C}$. If a quasi-$n$-adic matrix $C'$ is defined similarly but with $C_k'=M_{\mathbf{x}_k}$ if $k\in\{i,j\}$ and $C_k'=\boldzero$ otherwise, a similar result follows, bringing the number of weight-$2v$ codewords to at least $2n^{\ell}$.
From this argument, it is easy to see that if the number of distinct blocks is $w$, then the number of weight-$2v$ codewords is at least $2\binom{w}{2}n^{\ell}$ since there are $\binom{w}{2}$ ways to pick $i$ and $j$ with $i<j$. In either case, we have $d(\mathcal{C})\leq2v$.

(3) Let $u$ be even. Then, applying Theorem~\ref{thm_centralizer_in_signature}, we get
\begin{equation*}
HH^{\top} = \sum_{i=0}^{u-1}M_{\mathbf{x}_i}M_{\mathbf{x}_i}^{\top} = \sum_{i=0}^{u-1}M_{\mathbf{x}_i}M_{\mathbf{x}_i} = \sum_{i=0}^{u-1}M_{\mathbf{x}_i}^2 = \sum_{i=0}^{u-1}vI_{n^{\ell}} = uvI_{n^{\ell}} = \boldzero_{n^{\ell}}
\end{equation*}
over $\mathbb{F}_2$. This concludes the proof.
\end{proof}

\begin{example}
\label{example_centralizer_Construction_B}
As in Example~\ref{example_centralizer_Construction_A}, take $n=4$, $\ell=3$, and $a=0$, so $$C_{\mathcal{M}_{n,\ell}}(M_{\mathbf{0}})=\left\{M_{\mathbf{b}}\mid {\mathbf{b}}\in\{{\mathbf{0}},{\mathbf{2}},{\mathbf{8}},{\mathbf{10}},{\mathbf{32}},{\mathbf{34}},{\mathbf{40}},{\mathbf{42}}\}\right\}.$$
Let $u=4$ and $v=3$. For $i\in[u]$, define $\mathbf{x}_i$ such that $\mathsf{supp}(\mathbf{x}_0)=\{0,2,8\}$, $\mathsf{supp}(\mathbf{x}_1)=\{0,2,32\}$, $\mathsf{supp}(\mathbf{x}_2)=\{0,2,40\}$, and $\mathsf{supp}(\mathbf{x}_3)=\{0,8,32\}$.
The parity-check matrix $H=\left[\begin{matrix}M_{\mathbf{x}_0} & M_{\mathbf{x}_1} & M_{\mathbf{x}_2} & M_{\mathbf{x}_3}\end{matrix}\right]$ gives a linear code with parameters [256,192,4].
To construct this matrix $H$, $\mathbf{x}_i$ was chosen to minimize the number of 4-cycles introduced in each iteration.
This selection gives $\mathcal{N}_4=1152$.
The corresponding CSS code has parameters $\llbracket256,128,4\rrbracket$.
\end{example}

For Construction B, notice that this way of picking the blocks is sufficient, but not necessary, to satisfy the orthogonality condition $HH^{\top}=\boldzero$.
Consider the parity-check matrix $H=\left[\begin{matrix}M_{\mathbf{x}_0} & M_{\mathbf{x}_1} & M_{\mathbf{x}_2} & M_{\mathbf{x}_3}\end{matrix}\right]$ with $\mathsf{supp}(\mathbf{x}_0)=\{33,48,53\}$, $\mathsf{supp}(\mathbf{x}_1)=\{19,30,34\}$, $\mathsf{supp}(\mathbf{x}_2)=\{10,22,38\}$, and $\mathsf{supp}(\mathbf{x}_3)=\{2,18,54\}$.
This matrix $H$ satisfies $HH^{\top}=\boldzero$, but each block $M_{\mathbf{x}_i}$ is composed of $n$-adic matrices that do not belong to the same centralizer.
For instance, in the case of the first block $M_{\mathbf{x}_0}$, the centralizers $C_{\mathcal{M}_{n,\ell}}\left(M_{\mathbf{33}}\right)$, $C_{\mathcal{M}_{n,\ell}}\left(M_{\mathbf{48}}\right)$, and $C_{\mathcal{M}_{n,\ell}}\left(M_{\mathbf{53}}\right)$ are pairwise disjoint.

\subsection{Construction C}
\label{nadics_construction_C}
Here we propose our most promising construction.
Let $n$ be odd and let $H_\sfX = [M_\ba|M_\bb]$ and $H_\sfZ = [M_\bc|M_\bd]$ be block $n$-adic matrices.
If we impose the condition $\bc = \bb^\vee$ and $\bd=\ba^\vee$, then
\begin{equation*}
H_\sfX H_\sfZ^\top = M_\ba M_{\bb^\vee} + M_{\bb}M_{\ba^\vee} = C_{\ba * \bb} + C_{\bb*\ba} = \boldzero,
\end{equation*}
where the second equation follows by Remark~\ref{R-convolution}(3).
This is motivated by the fact that, in general,
\begin{equation*}
H_\sfX H_\sfZ^\top = \boldzero \iff \widehat{\ba}(\bx) \widehat{\bc}(-\bx) = \widehat{\bb}(\bx) \widehat{\bd}(-\bx) \text{ for all } \bx.
\end{equation*}
In particular, if we denote $S_\bv = \{\bx\mid \widehat{\bv}(\bx) \neq 0\}$, then a necessary  condition for $H_\sfX H_\sfZ^\top = \boldzero$ is $S_\ba\cap (-S_\bc) = S_\bb\cap (-S_\bd)$.
Finally, the dimension of the respective CSS codes is $k = 2n^\ell - |S_\ba\cup S_\bb| - |S_\bc \cup S_\bd|$. This follows from the proof of Theorem~\ref{T-invertible}. Since the Fourier matrix $F$ diagonalizes $C_\ba$ and $C_\bb$ simultaneously, the rank of $H_\sfX=[C_\ba P\,|\,C_\bb P]$ equals the number of $\bx$ with $\widehat{\ba}_\bx\neq0$ or $\widehat{\bb}_\bx\neq0$, namely $|S_\ba\cup S_\bb|$, and similarly for $H_\sfZ$.
\begin{example}\label{exa-2block}
Let $n=5$ and $\ell=2$. For $i=1,2,3$, consider the matrices $H_{\mathsf{X}}^i=[M_{\mathbf{a}_i}|M_{\mathbf{b}_i}]$ and $H_{\mathsf{Z}}^i=[M_{\mathbf{c}_i}|M_{\mathbf{d}_i}]$ satisfying
\begin{multicols}{3}
\noindent
\begin{align*}
\mathsf{supp}(\mathbf{a}_1)&=\{0, 5, 11, 20\}, \\
\mathsf{supp}(\mathbf{b}_1)&=\{0, 1, 4, 24\}, \\
\mathsf{supp}(\mathbf{c}_1)&=\{0, 1, 4, 6\}, \\
\mathsf{supp}(\mathbf{d}_1)&=\{0, 5, 19, 20\}, \\
\mathsf{supp}(\mathbf{a}_2)&=\{1, 2, 3, 4, 5\}, \\
\mathsf{supp}(\mathbf{b}_2)&=\{0, 4, 6, 12, 23\}, \\
\mathsf{supp}(\mathbf{c}_2)&=\{0, 1, 7, 18, 24\}, \\
\mathsf{supp}(\mathbf{d}_2)&=\{1, 2, 3, 4, 20\}, \\
\mathsf{supp}(\mathbf{a}_3)&=\{0, 6, 12, 19, 23\}, \\
\mathsf{supp}(\mathbf{b}_3)&=\{0, 6, 14, 18, 22\}, \\
\mathsf{supp}(\mathbf{c}_3)&=\{0, 8, 12, 16, 24\}, \\
\mathsf{supp}(\mathbf{d}_3)&=\{0, 7, 11, 18, 24\}.
\end{align*}
\end{multicols}
\noindent Each pair $H_{\mathsf{X}}^i,H_{\mathsf{Z}}^i$ satisfy the orthogonality condition $H_{\sf X}^i{H_{\sf Z}^i}^\top = \boldzero$ and gives CSS codes with parameters $\llbracket50,2,9\rrbracket$, $\llbracket50,8,8\rrbracket$, and $\llbracket50,16,6\rrbracket$, respectively. In terms of the number of 4-cycles of these matrices, both $H_{\mathsf{X}}^1$ and $H_{\mathsf{Z}}^1$ have $\mathcal{N}_4=125$, both $H_{\mathsf{X}}^2$ and $H_{\mathsf{Z}}^2$ have $\mathcal{N}_4=475$, and both $H_{\mathsf{X}}^3$ and $H_{\mathsf{Z}}^3$ have $\mathcal{N}_4=400$.
\end{example}
\begin{remark}
These examples suggest that the construction can yield CSS codes with competitive parameters at short block lengths.
The second CSS code in the previous example has parameters $\llbracket50,8,8\rrbracket$ and rate $0.16$, compared with the rate $0.125$ for the $\llbracket48,6,8\rrbracket$ code A3 of~\cite{PanteleevKalachev2021}.
It therefore encodes two additional logical qubits at the same distance, using two additional physical qubits.
Similarly, the third code, with parameters $\llbracket50,16,6\rrbracket$, has rate 0.32, compared with 0.25 for the $\llbracket56,14,6\rrbracket$ code of ~\cite[Table 5]{WangMueller2026}, while using six fewer physical qubits at the same distance. In both comparisons, the rate improvement is accompanied by an increase in the weight of the presented check generators from 8 to 10.
We are cautiously optimistic that such a construction can be further optimized and has the potential to yield competitive CSS codes.
\end{remark}

\section{Multiplication of $n$-adic Matrices}
\label{sec:multiplication_nadics}

Large structured matrices are often stored and manipulated through a small amount of defining data. In code-based cryptography, for instance, quasi-dyadic public keys are represented by signatures, and efficient dyadic operations on these signatures were designed in~\cite{banegas2020designing}. Products of $n$-adic matrices arise in the same way in our setting. If $H_\sfX=[A_{i,j}]$ and $H_\sfZ=[B_{k,j}]$ are quasi-$n$-adic parity-check matrices, then the $(i,k)$ block of $H_\sfX H_\sfZ^\top$ is $\sum_{j}A_{i,j}B_{k,j}$, since $n$-adic matrices are symmetric. Thus, verifying the orthogonality condition $H_\sfX H_\sfZ^\top=\boldzero$, as in Constructions~A,~B, and~C in Section~\ref{sec:generalization}, reduces to computing products of pairs of $n$-adic matrices, which are composed of $n$-adic permutation matrices.

Given two $n$-adic permutation matrices $A$ and $B$ with signature rows $\sigma_A$ and $\sigma_B$, respectively, we are interested in computing the product $AB$ efficiently. By Theorem~\ref{thm_nadics_circulant_block}, this product is not an $n$-adic matrix, but a block-circulant matrix, so we use the notation $\sigma_{AB}^{\text{circ}}$ to denote the signature row of this block-circulant matrix. From the proof of Theorem~\ref{thm_nadics_circulant_block}, it is not difficult to see that the product of an even number of $n$-adic permutation matrices is a block-circulant permutation matrix, while the product of an odd number of $n$-adic permutation matrices is again an $n$-adic permutation matrix.
In this section, we present an efficient strategy to multiply an arbitrary number of $n$-adic matrices over a commutative ring $R$ (and not just for the binary case).
The key feature of our multiplication strategy is that we multiply an arbitrary number of $n$-adic matrices from their signature rows alone, without forming the $N\times N$ matrices.

Throughout this section, $R$ denotes a commutative ring, for example $\mathbb{F}_2$, $\mathbb{F}_q$, or $\mathbb{Z}_m$. An $n$-adic matrix over $R$ is defined as in Definition~\ref{def-nadic}, with entries in $R$, and it is determined by its signature row $\sigma_A\in R^N$. For a vector $\bv\in R^N$, we write $\bv[i]$ for its $i$th coordinate $v_i$, and $\mathbf{e}_k$ denotes the $k$th standard basis vector of $R^N$.

\subsection{Efficient Multiplication}
\label{subsec:efficient_multiplication}

Suppose that $A$ and $B$ are two $N\times N$ $n$-adic matrices with signature rows $\sigma_A$ and $\sigma_B$, respectively, over $R$.
Then there are $n$-adic permutation matrices $A_{\mathbf{a}_i}$ and $B_{\mathbf{b}_j}$, and constants $\alpha_i,\beta_j\in R$, for $i\in[{\sf wt}(\sigma_A)]$ and $j\in[{\sf wt}(\sigma_B)]$, such that
$A=\sum_{i=0}^{{\sf wt}(\sigma_A)-1}\alpha_i A_{\mathbf{a}_i}$
and $B=\sum_{j=0}^{{\sf wt}(\sigma_B)-1}\beta_j B_{\mathbf{b}_j}$.
Notice that
\begin{equation*}
AB=\sum_{i=0}^{{\sf wt}(\sigma_A)-1}\sum_{j=0}^{{\sf wt}(\sigma_B)-1}\alpha_i\beta_j A_{\mathbf{a}_i}B_{\mathbf{b}_j},
\end{equation*}
so determining $\sigma_{AB}^{\text{circ}}$ depends on every $\sigma_{\alpha_i\beta_jA_{\mathbf{a}_i}B_{\mathbf{b}_j}}^{\text{circ}}$.
Since $A_{\mathbf{a}_i}$ and $B_{\mathbf{b}_j}$ are $n$-adic permutation matrices, suppose that they have a one in positions $a_i$ and $b_j$ of their respective signature rows, and that $\mathbf{a}_i=(a_{i,0},a_{i,1},a_{i,2},\dots,a_{i,\ell-1})\in\mathbb{Z}_n^\ell$ and $\mathbf{b}_j=(b_{j,0},b_{j,1},b_{j,2},\dots,b_{j,\ell-1})\in\mathbb{Z}_n^\ell$, respectively.
From the proof of Theorem~\ref{thm_nadics_circulant_block}, the block-circulant structure of the product $A_{\mathbf{a}_i}B_{\mathbf{b}_j}$ is determined by the sequence of linear permutation polynomials ${\left(x+\left(b_{j,\ell-z}-a_{i,\ell-z}\right)\right)}_{1\leq z\leq\ell}$.
Hence, the signature row $\sigma_{\alpha_i\beta_jA_{\mathbf{a}_i}B_{\mathbf{b}_j}}^{\text{circ}}$ of $\alpha_i\beta_jA_{\mathbf{a}_i}B_{\mathbf{b}_j}$ has an $\alpha_i\beta_j$ in position $\mathbb{Z}(\mathbf{b}_j-\mathbf{a}_i)$, which denotes the integer with $n$-ary representation $\mathbf{b}_j-\mathbf{a}_i$, and 0 everywhere else, i.e., $\sigma_{\alpha_i\beta_jA_{\mathbf{a}_i}B_{\mathbf{b}_j}}^{\text{circ}}=\alpha_i\beta_j\mathbf{e}_{\mathbb{Z}(\mathbf{b}_j-\mathbf{a}_i)}$, where $\mathbf{e}_k$ denotes the $k$th element in the standard basis for $R^N$.
Since $AB$ is the sum of all the block-circulant matrices $\alpha_i\beta_j A_{\mathbf{a}_i}B_{\mathbf{b}_j}$ over $R$, we have \begin{equation}
\label{eq_signature_product_two}
\sigma_{AB}^{\text{circ}}=\sum_{i=0}^{{\sf wt}(\sigma_A)-1}\sum_{j=0}^{{\sf wt}(\sigma_B)-1}\alpha_i\beta_j\mathbf{e}_{\mathbb{Z}(\mathbf{b}_j-\mathbf{a}_i)}\in R^N.
\end{equation} Equivalently, $\sigma_{AB}^{\text{circ}}=\sigma_A*\sigma_B^\vee$, in agreement with Remark~\ref{R-convolution}(3), whose proof is valid over any commutative ring.
\begin{algorithm}[t]
\caption{Multiplication of $n$-adic matrices}
\label{algorithm_multiplication_two_nadic_matrices}
\begin{algorithmic}[0]
\Input{$n\geq2,\ell\in\mathbb{N}$, $N=n^\ell$, $\sigma_A,\sigma_B\in R^N$.}
\State{\textbf{Output:} $\sigma_{AB}^{\text{circ}}$.}
\State{Initialize $\sigma_{AB}^{\text{circ}}\gets(0,0,\dots,0)\in R^N$.}
\State{$N_A\gets\left\{(\alpha_i,\mathbf{a}_i)=(\sigma_A[i],\mathbf{i})\mid\sigma_A[i]\neq0\right\}$}
\State{$N_B\gets\left\{(\beta_j,\mathbf{b}_j)=(\sigma_B[j],\mathbf{j})\mid\sigma_B[j]\neq0\right\}$}
\For{$(\alpha_i,\mathbf{a}_i)$ in $N_A$}
    \For{$(\beta_j,\mathbf{b}_j)$ in $N_B$}
    \State{$\sigma_{\alpha_i\beta_jA_{\mathbf{a}_i}B_{\mathbf{b}_j}}^{\text{circ}}\gets$ vector in $R^N$ with an $\alpha_i\beta_j$ in position $\mathbb{Z}(\mathbf{b}_j-\mathbf{a}_i)$ and 0 everywhere else.}
    \State{$\sigma_{AB}^{\text{circ}}+=\sigma_{\alpha_i\beta_jA_{\mathbf{a}_i}B_{\mathbf{b}_j}}^{\text{circ}}$}
    \EndFor
\EndFor
\State \Return $\sigma_{AB}^{\text{circ}}$
\end{algorithmic}
\end{algorithm}
We propose this multiplication strategy in Algorithm \ref{algorithm_multiplication_two_nadic_matrices}.
For a vector $\mathbf{v}\in R^N$, let $\mathbf{v}[i]$ denote its $i$th coordinate $v_i$.

\begin{example}
\label{example_multiplication_two_nadic_matrices}
Let $n=2$ and $\ell=3$, and consider the two binary $N\times N$ dyadic matrices $A$ and $B$ with signature rows $\sigma_A=(1,0,1,1,0,0,0,0)$ and $\sigma_B=(0,0,0,0,1,1,0,1)$. We compute $\sigma_{AB}^{\text{circ}}$ using Algorithm \ref{algorithm_multiplication_two_nadic_matrices}. Notice that $N_A=\left\{(1,\mathbf{0}),(1,\mathbf{2}),(1,\mathbf{3})\right\}$ and $N_B=\left\{(1,\mathbf{4}),(1,\mathbf{5}),(1,\mathbf{7})\right\}$. Then
\begin{multicols}{3}
\noindent
\begin{align*}
\sigma_{A_{\mathbf{0}}B_{\mathbf{4}}}^{\text{circ}} &= \mathbf{e}_{\mathbb{Z}(\mathbf{4}-\mathbf{0})} = \mathbf{e}_{4}, \\
\sigma_{A_{\mathbf{0}}B_{\mathbf{5}}}^{\text{circ}} &= \mathbf{e}_{\mathbb{Z}(\mathbf{5}-\mathbf{0})} = \mathbf{e}_{5}, \\
\sigma_{A_{\mathbf{0}}B_{\mathbf{7}}}^{\text{circ}} &= \mathbf{e}_{\mathbb{Z}(\mathbf{7}-\mathbf{0})} = \mathbf{e}_{7}, \\
\sigma_{A_{\mathbf{2}}B_{\mathbf{4}}}^{\text{circ}} &= \mathbf{e}_{\mathbb{Z}(\mathbf{4}-\mathbf{2})} = \mathbf{e}_{6}, \\
\sigma_{A_{\mathbf{2}}B_{\mathbf{5}}}^{\text{circ}} &= \mathbf{e}_{\mathbb{Z}(\mathbf{5}-\mathbf{2})} = \mathbf{e}_{7}, \\
\sigma_{A_{\mathbf{2}}B_{\mathbf{7}}}^{\text{circ}} &= \mathbf{e}_{\mathbb{Z}(\mathbf{7}-\mathbf{2})} = \mathbf{e}_{5}, \\
\sigma_{A_{\mathbf{3}}B_{\mathbf{4}}}^{\text{circ}} &= \mathbf{e}_{\mathbb{Z}(\mathbf{4}-\mathbf{3})} = \mathbf{e}_{7}, \\
\sigma_{A_{\mathbf{3}}B_{\mathbf{5}}}^{\text{circ}} &= \mathbf{e}_{\mathbb{Z}((\mathbf{5}-\mathbf{3})} = \mathbf{e}_{6}, \\
\sigma_{A_{\mathbf{3}}B_{\mathbf{7}}}^{\text{circ}} &= \mathbf{e}_{\mathbb{Z}(\mathbf{7}-\mathbf{3})} = \mathbf{e}_{4}.
\end{align*}
\end{multicols}
\noindent Therefore, $\sigma_{AB}^{\text{circ}}=2\mathbf{e}_{4}+2\mathbf{e}_{5}+2\mathbf{e}_{6}+3\mathbf{e}_{7}=\mathbf{e}_{7}=(0,0,0,0,0,0,0,1)$ over $\mathbb{F}_2$.
Notice that $\mathbf{7}=(c_0,c_1,c_2)=(1,1,1)\in\mathbb{Z}_2^3$, so to complete the block-circulant matrix $AB$ from $\sigma_{AB}^{\text{circ}}$, we first obtain the sequence of linear permutation polynomials $(f_{c_2},f_{c_1},f_{c_0})=(x+1,x+1,x+1)$.
Then the lifting process follows
\begin{equation*}
\underbrace{\left[\begin{matrix}1\end{matrix}\right]}_{B_0} \stackrel{f_{c_2}}{\longrightarrow} \underbrace{\left[\begin{matrix} 0&1 \\ 1&0 \end{matrix}\right]}_{B_1} \stackrel{f_{c_1}}{\longrightarrow} \underbrace{\left[\begin{array}{cc|cc} 0&0&0&1 \\ 0&0&1&0 \\\hline 0&1&0&0 \\ 1&0&0&0 \end{array}\right]}_{B_2} \stackrel{f_{c_0}}{\longrightarrow} \underbrace{\left[\begin{array}{cc|cc|cc|cc} 0&0&0&0&0&0&0&1 \\
0&0&0&0&0&0&1&0 \\ \hline
0&0&0&0&0&1&0&0 \\
0&0&0&0&1&0&0&0 \\ \hline
0&0&0&1&0&0&0&0 \\
0&0&1&0&0&0&0&0 \\ \hline
0&1&0&0&0&0&0&0 \\
1&0&0&0&0&0&0&0 \end{array}\right]}_{B_3}
\end{equation*}
and $AB=B_3$.
\end{example}

The complexity of Algorithm~\ref{algorithm_multiplication_two_nadic_matrices} is determined by the different operations involved.
Let us consider the case where $R=\mathbb{Z}_m$.
The construction of the sets $N_A$ and $N_B$ has complexity $\mathcal{O}(\log_n(N))=\mathcal{O}(\ell)$, which is the complexity of determining the $n$-ary representation $\mathbf{i}$ and $\mathbf{j}$ of the integers $i$ and $j$, respectively, satisfying $\sigma_A[i]\neq0$ and $\sigma_B[j]\neq0$, respectively.
This is the case if we know exactly the $i$'s and $j$'s that give nonzero entries in the signature row; otherwise, the complexity is $\mathcal{O}(N\ell)$ since we will need to read all the entries in the signature row.
To determine $\sigma_{\alpha_i\beta_jA_{\mathbf{a}_i}B_{\mathbf{b}_j}}^{\text{circ}}$, it is necessary to perform one multiplication $\alpha_i\beta_j$ in $\mathbb{Z}_m$ with complexity $\mathcal{O}\left(\ell^2\right)$, $\ell$ additions in $\mathbb{Z}_m$ to compute $\mathbf{b}_j-\mathbf{a}_i$, each of which has complexity $\mathcal{O}(\ell)$, and to determine the integer $\mathbb{Z}(\mathbf{b}_j-\mathbf{a}_i)$, which has complexity $\mathcal{O}\left(\ell^2\right)$.
Finally, an additional addition in $\mathbb{Z}_m$ is required when adding $\alpha_i\beta_j$ to the position $\mathbb{Z}(\mathbf{b}_j-\mathbf{a}_i)$ of $\sigma_{AB}^{\text{circ}}$ in the corresponding iteration.
Therefore, the global complexity of Algorithm~\ref{algorithm_multiplication_two_nadic_matrices} is $\mathcal{O}\left(\ell^2\right)$. For comparison, forming $AB$ from the full $N\times N$ matrices has complexity $\mathcal{O}(N^\omega)$, where $\omega$ is the matrix multiplication exponent.
The worst-case scenario has $\omega=3$. If $R$ is an arbitrary commutative ring, then the complexity of Algorithm~\ref{algorithm_multiplication_two_nadic_matrices} is determined in the same way, but considering the complexity of performing additions and multiplications in $R$.

Consider another $N\times N$ $n$-adic matrix $C$ with signature row $\sigma_C$. We can write $C=\sum_{k=0}^{{\sf wt}(\sigma_C)-1}\gamma_k C_{\mathbf{c}_k}$, where $C_{\mathbf{c}_k}$ is an $n$-adic permutation matrix and $\gamma_k\in R$ for $k\in[{\sf wt}(\sigma_C)]$. Then
\begin{equation*}
ABC=\sum_{i=0}^{{\sf wt}(\sigma_A)-1}\sum_{j=0}^{{\sf wt}(\sigma_B)-1}\sum_{k=0}^{{\sf wt}(\sigma_C)-1}\alpha_i\beta_j\gamma_k A_{\mathbf{a}_i}B_{\mathbf{b}_j}C_{\mathbf{c}_k},
\end{equation*}
and since each term involves the product $A_{\mathbf{a}_i}B_{\mathbf{b}_j}C_{\mathbf{c}_k}$ of an odd number of $n$-adic permutation matrices, determining $\sigma_{ABC}$ depends on every $\sigma_{\alpha_i\beta_j\gamma_kA_{\mathbf{a}_i}B_{\mathbf{b}_j}C_{\mathbf{c}_k}}$.
If each $C_{\mathbf{c}_k}$ has a one in position $c_k$ of its signature row with
$\mathbf{c}_k=(c_{k,0},c_{k,1},c_{k,2},\dots,c_{k,\ell-1})\in\mathbb{Z}_n^\ell$, then the $n$-adic structure of the product $A_{\mathbf{a}_i}B_{\mathbf{b}_j}C_{\mathbf{c}_k}$ is determined by the sequence of linear permutation polynomials ${\left((n-1)x+\left(c_{k,\ell-z}-b_{j,\ell-z}+a_{i,\ell-z}\right)\right)}_{1\leq z\leq\ell}$.
This means that the signature row $\sigma_{\alpha_i\beta_j\gamma_k A_{\mathbf{a}_i}B_{\mathbf{b}_j}C_{\mathbf{c}_k}}$ of $\alpha_i\beta_j\gamma_kA_{\mathbf{a}_i}B_{\mathbf{b}_j}C_{\mathbf{c}_k}$ is
$\alpha_i\beta_j\gamma_k\mathbf{e}_{\mathbb{Z}(\mathbf{c}_k-\mathbf{b}_j+\mathbf{a}_i)}$.
Since $ABC$ is the sum of all the $n$-adic matrices $\alpha_i\beta_j\gamma_k A_{\mathbf{a}_i}B_{\mathbf{b}_j}C_{\mathbf{c}_k}$ over $R$, we have
\begin{equation*}
\sigma_{ABC}=\sum_{i=0}^{{\sf wt}(\sigma_A)-1}\sum_{j=0}^{{\sf wt}(\sigma_B)-1}\sum_{k=0}^{{\sf wt}(\sigma_C)-1}\alpha_i\beta_j\gamma_k\mathbf{e}_{\mathbb{Z}(\mathbf{c}_k-\mathbf{b}_j+\mathbf{a}_i)}\in R^N.
\end{equation*}
In the following theorem, we generalize this multiplication strategy for an arbitrary number of $n$-adic matrices.

\begin{theorem}
\label{thm_multiplication_nadics}
For a positive integer $k$, let $A_i$ be an $N\times N$ $n$-adic matrix over $R$ with signature row $\sigma_{A_i}$ for each $i\in[k]$.
Write $A_i=\sum_{j_i=0}^{{\sf wt}(\sigma_{A_i})-1}\alpha_{ij_i} A_{\mathbf{a}_{ij_i}}$, where $A_{\mathbf{a}_{ij_i}}$ is an $n$-adic permutation matrix and $\alpha_{ij_i}\in R$ for $j_i\in[{\sf wt}(\sigma_{A_i})]$.
Then
\begin{equation*}
A_0A_1\cdots A_{k-1}=\sum_{j_0=0}^{{\sf wt}(\sigma_{A_0})-1}\sum_{j_1=0}^{{\sf wt}(\sigma_{A_1})-1}\cdots\sum_{j_{k-1}=0}^{{\sf wt}(\sigma_{A_{k-1}})-1} \alpha_{0j_0}\alpha_{1j_1}\cdots \alpha_{{k-1},j_{k-1}} A_{\mathbf{a}_{0j_0}}A_{\mathbf{a}_{1j_1}}\cdots A_{\mathbf{a}_{{k-1},j_{k-1}}},
\end{equation*}
and the signature row of $A_0A_1\cdots A_{k-1}$ is given by
\begin{equation*}
\sigma_{A_0A_1\cdots A_{k-1}}^{\text{circ}} = \sum_{j_0=0}^{{\sf wt}(\sigma_{A_0})-1}\sum_{j_1=0}^{{\sf wt}(\sigma_{A_1})-1}\cdots\sum_{j_{k-1}=0}^{{\sf wt}(\sigma_{A_{k-1}})-1} \sigma_{\alpha_{0j_0}\alpha_{1j_1}\cdots \alpha_{{k-1},j_{k-1}} A_{\mathbf{a}_{0j_0}}A_{\mathbf{a}_{1j_1}}\cdots A_{\mathbf{a}_{{k-1},j_{k-1}}}}^{\text{circ}}
\end{equation*}
if $k$ is even, or by
\begin{equation*}
\sigma_{A_0A_1\cdots A_{k-1}} = \sum_{j_0=0}^{{\sf wt}(\sigma_{A_0})-1}\sum_{j_1=0}^{{\sf wt}(\sigma_{A_1})-1}\cdots\sum_{j_{k-1}=0}^{{\sf wt}(\sigma_{A_{k-1}})-1} \sigma_{\alpha_{0j_0}\alpha_{1j_1}\cdots \alpha_{{k-1},j_{k-1}} A_{\mathbf{a}_{0j_0}}A_{\mathbf{a}_{1j_1}}\cdots A_{\mathbf{a}_{{k-1},j_{k-1}}}}
\end{equation*}
if $k$ is odd.
\end{theorem}
\begin{proof}
This follows straightforwardly from the previous discussion.
\end{proof}

\begin{remark}
The multiple sum in Theorem~\ref{thm_multiplication_nadics} has $\prod_{t}\mathsf{wt}(\sigma_{A_t})$ nonzero terms. In practice, it is more efficient to compute the product from left to right, one factor at a time. At each step, the current partial product is either an $n$-adic or block-circulant matrix, and it is multiplied by the next $n$-adic factor using the rules $M_{\mathbf{a}}M_{\mathbf{b}}=C^{\text{circ}}_{\mathbf{b}-\mathbf{a}}$ and $C^{\text{circ}}_{\mathbf{d}}M_{\mathbf{c}}=M_{\mathbf{c}-\mathbf{d}}$ by Theorem~\ref{thm_nadics_circulant_block}. Each step is a signature-level computation of the same form as Algorithm~\ref{algorithm_multiplication_two_nadic_matrices}, so at no point is an $N\times N$ matrix formed.
\end{remark}

\subsection{Inverse of $n$-adic Matrices}
\label{subsec:nadic_inversion}

Given the signature $\sigma_A$ of an $n$-adic matrix $A$, we now use the multiplication strategy of Section~\ref{subsec:efficient_multiplication} to decide whether $A$ is invertible and, if so, to compute the signature of $A^{-1}$. The idea is to seek the inverse among $n$-adic matrices. Specifically, we write a candidate $B$ with an unknown signature $\sigma_B=(\beta_0,\beta_1,\dots,\beta_{N-1})$ and impose $AB=I_N$. Since the signature of $AB$ depends linearly on $\sigma_B$, this condition becomes a system of $N$ linear equations in $N$ unknowns. In Example~\ref{example_inverse_nadic_matrices}, we exemplify this strategy to determine the inverse of an $n$-adic matrix. We use the following basic result from linear algebra.

\begin{lemma}
\label{lemma_invertible_matrix_modn}
A matrix $A\in R^{N\times N}$ is invertible over $R$ if and only if $\det A$ is a unit in $R$. In particular, a square matrix $A$ with entries in $\mathbb{Z}_m$ is invertible over $\mathbb{Z}_m$ if and only if $\gcd(\det A,m)=1$.
\end{lemma}

\begin{example}
\label{example_inverse_nadic_matrices}
Let $n=3$ and $\ell=2$, and consider the $3$-adic matrix $A$ with signature row $\sigma_A=(0,1,1,0,0,0,0,0,0)$ over $\mathbb{Z}_m$, where $m\geq 2$ is specified below. Let $B$ be a $3$-adic matrix with unknown signature row $\sigma_B=(\beta_0,\beta_1,\beta_2,\beta_3,\beta_4,\beta_5,\beta_6,\beta_7,\beta_8)$. Using Algorithm \ref{algorithm_multiplication_two_nadic_matrices}, we get
\begin{multicols}{3}
\noindent
\begin{align*}
\sigma_{A_{\mathbf{1}}B_{\mathbf{0}}}^{\text{circ}} &= \beta_0\mathbf{e}_{\mathbb{Z}(\mathbf{0}-\mathbf{1})} = \beta_0\mathbf{e}_{2}, \\
\sigma_{A_{\mathbf{1}}B_{\mathbf{1}}}^{\text{circ}} &= \beta_1\mathbf{e}_{\mathbb{Z}(\mathbf{1}-\mathbf{1})} = \beta_1\mathbf{e}_{0}, \\
\sigma_{A_{\mathbf{1}}B_{\mathbf{2}}}^{\text{circ}} &= \beta_2\mathbf{e}_{\mathbb{Z}(\mathbf{2}-\mathbf{1})} = \beta_2\mathbf{e}_{1}, \\
\sigma_{A_{\mathbf{1}}B_{\mathbf{3}}}^{\text{circ}} &= \beta_3\mathbf{e}_{\mathbb{Z}(\mathbf{3}-\mathbf{1})} = \beta_3\mathbf{e}_{5}, \\
\sigma_{A_{\mathbf{1}}B_{\mathbf{4}}}^{\text{circ}} &= \beta_4\mathbf{e}_{\mathbb{Z}(\mathbf{4}-\mathbf{1})} = \beta_4\mathbf{e}_{3}, \\
\sigma_{A_{\mathbf{1}}B_{\mathbf{5}}}^{\text{circ}} &= \beta_5\mathbf{e}_{\mathbb{Z}(\mathbf{5}-\mathbf{1})} = \beta_5\mathbf{e}_{4}, \\
\sigma_{A_{\mathbf{1}}B_{\mathbf{6}}}^{\text{circ}} &= \beta_6\mathbf{e}_{\mathbb{Z}(\mathbf{6}-\mathbf{1})} = \beta_6\mathbf{e}_{8}, \\
\sigma_{A_{\mathbf{1}}B_{\mathbf{7}}}^{\text{circ}} &= \beta_7\mathbf{e}_{\mathbb{Z}(\mathbf{7}-\mathbf{1})} = \beta_7\mathbf{e}_{6}, \\
\sigma_{A_{\mathbf{1}}B_{\mathbf{8}}}^{\text{circ}} &= \beta_8\mathbf{e}_{\mathbb{Z}(\mathbf{8}-\mathbf{1})} = \beta_8\mathbf{e}_{7}, \\
\sigma_{A_{\mathbf{2}}B_{\mathbf{0}}}^{\text{circ}} &= \beta_0\mathbf{e}_{\mathbb{Z}(\mathbf{0}-\mathbf{2})} = \beta_0\mathbf{e}_{1}, \\
\sigma_{A_{\mathbf{2}}B_{\mathbf{1}}}^{\text{circ}} &= \beta_1\mathbf{e}_{\mathbb{Z}(\mathbf{1}-\mathbf{2})} = \beta_1\mathbf{e}_{2}, \\
\sigma_{A_{\mathbf{2}}B_{\mathbf{2}}}^{\text{circ}} &= \beta_2\mathbf{e}_{\mathbb{Z}(\mathbf{2}-\mathbf{2})} = \beta_2\mathbf{e}_{0}, \\
\sigma_{A_{\mathbf{2}}B_{\mathbf{3}}}^{\text{circ}} &= \beta_3\mathbf{e}_{\mathbb{Z}(\mathbf{3}-\mathbf{2})} = \beta_3\mathbf{e}_{4}, \\
\sigma_{A_{\mathbf{2}}B_{\mathbf{4}}}^{\text{circ}} &= \beta_4\mathbf{e}_{\mathbb{Z}(\mathbf{4}-\mathbf{2})} = \beta_4\mathbf{e}_{5}, \\
\sigma_{A_{\mathbf{2}}B_{\mathbf{5}}}^{\text{circ}} &= \beta_5\mathbf{e}_{\mathbb{Z}(\mathbf{5}-\mathbf{2})} = \beta_5\mathbf{e}_{3}, \\
\sigma_{A_{\mathbf{2}}B_{\mathbf{6}}}^{\text{circ}} &= \beta_6\mathbf{e}_{\mathbb{Z}(\mathbf{6}-\mathbf{2})} = \beta_6\mathbf{e}_{7}, \\
\sigma_{A_{\mathbf{2}}B_{\mathbf{7}}}^{\text{circ}} &= \beta_7\mathbf{e}_{\mathbb{Z}(\mathbf{7}-\mathbf{2})} = \beta_7\mathbf{e}_{8}, \\
\sigma_{A_{\mathbf{2}}B_{\mathbf{8}}}^{\text{circ}} &= \beta_8\mathbf{e}_{\mathbb{Z}(\mathbf{8}-\mathbf{2})} = \beta_8\mathbf{e}_{6}.
\end{align*}
\end{multicols}
\noindent Hence, $\sigma_{AB}^{\text{circ}}=(\beta_1+\beta_2)\mathbf{e}_0 + (\beta_2+\beta_0)\mathbf{e}_1 + (\beta_0+\beta_1)\mathbf{e}_2 + (\beta_4+\beta_5)\mathbf{e}_3 + (\beta_5+\beta_3)\mathbf{e}_4 + (\beta_3+\beta_4)\mathbf{e}_5 + (\beta_7+\beta_8)\mathbf{e}_6 + (\beta_8+\beta_6)\mathbf{e}_7 + (\beta_6+\beta_7)\mathbf{e}_8$.
Now we impose the condition $\sigma_{AB}^{\text{circ}}=\sigma_{I}=
\mathbf{e}_0$ and obtain the system of linear equations $M\sigma_B^{\top}=\sigma_{I}^{\top} \mod m$, where $M$ is given by
\begin{equation*}
M = \left[\begin{matrix}
0&1&1&0&0&0&0&0&0 \\
1&0&1&0&0&0&0&0&0 \\
1&1&0&0&0&0&0&0&0 \\
0&0&0&0&1&1&0&0&0 \\
0&0&0&1&0&1&0&0&0 \\
0&0&0&1&1&0&0&0&0 \\
0&0&0&0&0&0&0&1&1 \\
0&0&0&0&0&0&1&0&1 \\
0&0&0&0&0&0&1&1&0
\end{matrix}\right].
\end{equation*}

Considering the augmented matrix $\left[M|\sigma_I^{\top}\right]$
and computing its Hermite normal form $\mathcal{H}$, we get the matrix
\begin{equation*}
\mathcal{H}=\left[\begin{array}{ccccccccc|c}
1&0&1&0&0&0&0&0&0&0 \\
0&1&1&0&0&0&0&0&0&1 \\
0&0&2&0&0&0&0&0&0&1 \\
0&0&0&1&0&1&0&0&0&0 \\
0&0&0&0&1&1&0&0&0&0 \\
0&0&0&0&0&2&0&0&0&0 \\
0&0&0&0&0&0&1&0&1&0 \\
0&0&0&0&0&0&0&1&1&0 \\
0&0&0&0&0&0&0&0&2&0 \\
\end{array}\right].
\end{equation*}
Notice that $\det(M)=8$. By Lemma~\ref{lemma_invertible_matrix_modn}, $M$ is invertible over $\mathbb{Z}_m$ for every $m$ satisfying $\gcd(8,m)=1$. In this case, $\sigma_B=(-2^{-1},2^{-1},2^{-1},0,0,0,0,0,0)$ and $A^{-1}=B$. This shows that $A$ is not invertible in the binary case. If we take $m=3$, for example, then $\sigma_B=(1,2,2,0,0,0,0,0,0)$.
\end{example}

In Algorithm \ref{algorithm_inverse_nadic_matrix}, we propose the inversion strategy exemplified in Example~\ref{example_inverse_nadic_matrices}.
\begin{algorithm}[t]
\caption{Inverse of $n$-adic matrices over $\mathbb{Z}_m$}
\label{algorithm_inverse_nadic_matrix}
\begin{algorithmic}[0]
\Input{$n\geq2,\ell\in\mathbb{N}$, $N=n^\ell$, $m \geq 2$, $\sigma_A\in\mathbb{Z}_m^N$.}
\State{\textbf{Output:} $\sigma_{A^{-1}}$ if $A$ is invertible over $\mathbb{Z}_m$.}
\State{Initialize $M\gets$ $N\times N$ all-zero matrix and $\sigma_I\gets\mathbf{e}_0\in\mathbb{Z}_m^N$.}
\State{$N_A\gets\left\{(\alpha_i,\mathbf{a}_i)=(\sigma_A[i],\mathbf{i})\mid\sigma_A[i]\neq0\right\}$}
\State{$N_B\gets\left\{(\beta_j,\mathbf{b}_j)=(\beta_j,\mathbf{j})\mid j\in[N]\right\}$}
\For{$(\alpha_i,\mathbf{a}_i)$ in $N_A$}
    \For{$(\beta_j,\mathbf{b}_j)$ in $N_B$}
        \State{$M[j,\mathbb{Z}(\mathbf{b}_j-\mathbf{a}_i)]=\alpha_i$}
    \EndFor
\EndFor
\State{$\mathcal{H}_M\gets$ Hermite normal form of augmented matrix $\left[M|\sigma_I^\top\right]$.}
\If{$\gcd\left(\prod_{i=0}^{N-1}\mathcal{H}_M[i,i],m\right)=1$}
    \State \Return Solution $\sigma_{A^{-1}}=\sigma_B$ to system of linear equations $\mathcal{H}_M$ over $\mathbb{Z}_m$.
\Else
    \State \Return ``Matrix $A$ is not invertible over $\mathbb{Z}_m$.''
\EndIf
\end{algorithmic}
\end{algorithm}

\section{Conclusion} \label{sec:conclusion}

In this paper, we studied $n$-adic matrices and the codes they define. We developed algebraic tools for analyzing large matrices using signature rows, providing information about the invertibility, rank, and orthogonality of $n$-adic matrices. We designed an efficient procedure for multiplying $n$-adic matrices using their signature rows and the associated permutation-polynomial data. We presented code constructions, classical and quantum, that do not require all constituent matrices to commute, relying instead on commuting subfamilies or on the commutative structure of the underlying group algebra.

This paper motivates several open questions. It would be interesting to characterize matrices that attain the upper bounds on the girth of the Tanner graph associated with $n$-adic or quasi-$n$-adic matrices. One may ask if it is possible to use $n$-adic matrices to obtain codes with asymptotically competitive parameters. While  $n$-adic matrices give rise to quantum codes, it is not yet determined what gates these codes support. It may be worthwhile to classify $n$-adic code constructions up to code equivalence, taking into account permutation or monomial automorphisms. Finally, one may consider this framework to construct codes over larger finite fields, including those with odd characteristic.

\printbibliography

\end{document}